\documentclass[a4paper,11pt]{article}
\usepackage{float}\usepackage{placeins}
\usepackage{jheppub} 
\makeatletter
\def\@fpheader{}
\makeatother

\usepackage{amsmath,amssymb,mathtools,bm}
\usepackage{graphicx,booktabs}
\usepackage[T1]{fontenc}
\graphicspath{{figures/}}
\newcommand{\dd}{\mathrm{d}}
\newcommand{\ee}{\mathrm{e}}
\newcommand{\FV}{\mathrm{FV}}
\newcommand{\TV}{\mathrm{TV}}
\newcommand{\lat}{\mathrm{lat}}
\newcommand{\vol}{\mathcal V}

\newcommand{\papertitle}{From local bubble nucleation to global conversion:\\ real-time false-vacuum decay in three spatial dimensions}
\newcommand{\paperabstract}{%
\abstract{We study thermal false-vacuum decay in three spatial dimensions using both Langevin and Hamiltonian lattice dynamics. On each trajectory we record when a growing domain first reaches a reference size (cluster crossing) and when the volume-averaged scalar field reaches a threshold (global conversion).
In Langevin simulations, the waiting time for crossing decreases more rapidly with temperature than the subsequent delay between crossing and conversion, while the cluster-crossing and global-conversion rates remain close throughout the temperature scan. Stronger damping slows bubble expansion and lengthens this delay. 
For Hamiltonian evolution, we prepare initial states from a softly constrained hybrid Monte Carlo ensemble, which is subsequently reweighted to approximate a hard constraint on the return probability. The Hamiltonian crossing rate is comparable to that measured in the Langevin temperature scan. It rises more steeply with temperature, reaching about twice the Langevin rate at the highest temperature. At the reference renormalization scale, the matched one-loop calculation captures the qualitative temperature dependence of the Langevin crossing rate but substantially underestimates its magnitude. Our results demonstrate that comparable decay rates can coexist with markedly different time scales for bubble formation and subsequent growth.
}
}

\title{\boldmath \papertitle }

\author[a]{Haiyang Wang,}
\emailAdd{hywang@stu.cqu.edu.cn}

\author[a]{Ligong Bian\footnote{Corresponding Author}}
\emailAdd{lgbycl@cqu.edu.cn}
\affiliation[a]{Department of Physics and Chongqing Key Laboratory for Strongly Coupled Physics, Chongqing University, Chongqing 401331, P. R. China}

\begin{document}
\raggedbottom
\emergencystretch=1em

\paperabstract
\maketitle
\flushbottom

\section{Introduction}
\label{sec:introduction}

A growing bubble can form in a metastable phase well before the spatially averaged field exhibits any appreciable change. In a finite volume, the time separating these two events depends on the bubble expansion speed and on whether additional bubbles nucleate while the first one grows~\cite{Rikvold:1994,BergDubey:2008}. In cosmological phase transitions, the combined history of bubble formation and expansion likewise governs the fraction of space remaining in the false vacuum~\cite{GuthWeinberg:1983,Turner:1992,Athron:2024}. This poses a practical question for real-time simulations: when does a decay rate extracted from a threshold on the spatial mean coincide with the rate at which growing bubbles first appear?

The semiclassical theory of false-vacuum decay relates the transition rate to a saddle point of the Euclidean action~\cite{Kobzarev:1974,Coleman:1977py,Callan:1977pt}. In the thermal-activation regime, this saddle corresponds to a critical bubble whose free-energy cost sets the exponential suppression of nucleation~\cite{Linde:1981zj,Affleck:1980ac,Linde:1983}. Within Kramers--Langer theory, the rate also depends on the dynamics near the saddle~\cite{Kramers:1940zz,Langer:1967,Langer:1969bc}. In field theory, a fluctuation that reaches the critical region may still recollapse; a dynamical prefactor accounts for the resulting reduction in the flux of escaping trajectories~\cite{GouldHirvonen2021,Hirvonen:2025kinetic,Gould:2026dynamics,Wang:2026ifp}. The subsequent expansion of a bubble across a finite simulation box introduces a further distinct time scale, which can be sensitive to the damping regime.

Nonperturbative lattice calculations can sample rare configurations near a dividing surface and propagate short real-time trajectories to determine which crossings contribute to the net flux~\cite{Moore:2001ew,Moore:2001af}. This strategy has been applied to electroweak and scalar phase transitions~\cite{GouldGuyerRummukainen2022,Gould:2024err,GouldKormuWeir2025,Gould:2026err}. Expanded ensembles extend the accessible range of bubble sizes in such calculations~\cite{Hallfors:2025,Zhou:2026}, while committor probabilities provide a statistical criterion for identifying critical bubbles~\cite{Dutka:2026jhep}. However, these methods often focus on the flux across the dividing surface, leaving the subsequent non-equilibrium bubble growth dynamics less explored.

When nucleation is frequent enough to observe directly, one can follow individual field configurations throughout the full transition. Early tests of thermal nucleation theory compared predicted free-energy barriers with simulations in one and two spatial dimensions~\cite{Alford:1993thermal,Alford:1993meta,Strumia:1999test}. Recent real-time simulations have uncovered spatial correlations among nucleation sites~\cite{Pirvu:2022cluster} and localized oscillating field precursors to bubble formation~\cite{Pirvu:2024jhep}. The time dependence of the decay rate and the evolution of the effective potential during the transition have also been examined~\cite{Batini:2024}. Interpreting measured rates requires care to ensure the field samples the thermal metastable state before decay~\cite{Pirvu:2024thermal,Pirvu:2024noneq}. In one spatial dimension, Hirvonen and Gould achieved quantitative agreement with Langer’s prediction for Hamiltonian evolution by initializing directly from a thermal metastable ensemble~\cite{Hirvonen:2026prl}.

In our earlier $(1+1)$-dimensional study, we observed multiple growing regions that appeared before the spatial mean signalled global conversion. In that regime, local and global criteria could yield substantially different decay rates~\cite{Wang:2026prd}. Here we extend this investigation to three spatial dimensions, where critical bubbles have extended surfaces, in contrast to the kink--antikink pairs that bound thin-wall bubbles in one spatial dimension. We track connected regions where the scalar field exceeds a predefined threshold and identify growing clusters using a volume criterion together with a growth consistency test. For each trajectory, we measure the delay between cluster crossing and global conversion. In Langevin simulations, we show that the two decay rates remain close across the temperature scan, while the waiting time for a growing cluster falls much more rapidly with temperature than the subsequent conversion delay. We also extract bubble-wall velocities to study how damping modifies bubble growth and to compute a nucleation rate from the remaining spatial fraction of the metastable phase.

To test the dynamical dependence of these observations, we also study Hamiltonian evolution initialized from thermal ensembles restricted to the metastable phase. Building on the approach of Ref.~\cite{Hirvonen:2026prl}, we employ an auxiliary stochastic evolution to estimate the probability that a configuration returns to the metastable phase before reaching the stable phase. This probability imposes a soft constraint on configurations sampled by hybrid Monte Carlo~\cite{Duane:1987hmc}. A subsequent reweighting step produces an approximately hard-restricted ensemble used to seed the Hamiltonian evolution. Although the preparation and dynamics differ, the resulting Hamiltonian crossing rates are comparable to those obtained in Langevin simulations. Bubble growth, however, proceeds faster under Hamiltonian dynamics, significantly shortening the conversion delay.

Finally, we match the lattice model to a three-dimensional continuum scalar theory. We compare the Langevin cluster-crossing rate with the one-loop nucleation rate computed around the critical bubble, and examine long-wavelength fluctuations in the metastable phase as well as lattice-spacing effects to understand the discrepancy between the numerical and perturbative results.

The remainder of this paper is organized as follows. Section~\ref{sec:model} introduces the scalar field model and the numerical framework for Langevin and Hamiltonian evolution. Section~\ref{sec:observables} defines the decay observables and describes the cluster-tracking and rate-extraction methods. Section~\ref{sec:results-langevin} examines how temperature and damping affect nucleation and bubble growth under Langevin dynamics. Section~\ref{sec:results-hamiltonian} presents the preparation of metastable ensembles and compares Hamiltonian and Langevin decay. Section~\ref{sec:matching} discusses lattice–continuum matching, the comparison with one-loop nucleation theory, and the lattice-spacing dependence of the measured rate. Finally, Section~\ref{sec:conclusion} summarizes our findings.
\section{Model and numerical framework}
\label{sec:model}

\subsection{The scalar theory and Langevin lattice dynamics}
\label{sec:lattice-dynamics}

We consider a real scalar field $\Phi(t,\bm x)$ in $(3+1)$-dimensional Minkowski spacetime, with canonical momentum $\Pi(t,\bm x)=\dot\Phi(t,\bm x)$ and classical Hamiltonian
\begin{equation}
 H[\Phi,\Pi]=\int\dd^3x\, \left[\frac12\Pi^2+\frac12(\bm\nabla\Phi)^2+V(\Phi)\right].
 \label{eq:dimensional-hamiltonian}
\end{equation}

We consider a general quartic potential
$V(\Phi)=h\Phi+A\Phi^2+\frac{g}{3}\Phi^3+\frac{\lambda}{4}\Phi^4$,
with $\lambda>0$. In natural units $\hbar=c=k_{\rm B}=1$, the mass dimensions are
$[\Phi]=[g]=1$, $[\Pi]=[A]=2$, $[h]=3$ and $[\lambda]=0$.
To set the units, we introduce a reference potential $V_{\rm ref}$ with $h=0$ and $A=m^2/2>0$. We choose $g/m$ and $\lambda$ such that a barrier separates the metastable minimum at $\Phi=0$ from a lower minimum at positive $\Phi$. The curvature mass $m=\sqrt{V_{\rm ref}''(0)}$ sets a common scale for all simulations and continuum calculations.

We remove dimensions by introducing
\begin{equation}
 \tilde t=mt,\quad \tilde{\bm x}=m\bm x,\quad
 \phi=\frac{\Phi}{m},\quad
 \pi=\frac{\Pi}{m^2},\quad
 \tilde V(\phi)=\frac{V(m\phi)}{m^4}.
 \label{eq:dimensionless-variables}
\end{equation}

The dimensionless Hamiltonian becomes
\begin{equation}
 \mathcal H[\phi,\pi]\equiv\frac{H}{m} =\int\dd^3\tilde{x}\left[\frac12\pi^2+\frac12(\tilde{\bm\nabla}\phi)^2 +\tilde V(\phi)\right].
 \label{eq:continuum-hamiltonian}
\end{equation}

The dimensionless potential retains the same polynomial form, with $\tilde h=h/m^3$, $\tilde A=A/m^2$ and $\tilde g=g/m$. The quartic coupling $\lambda$ is already dimensionless. For the reference potential, $\tilde h=0$ and $\tilde A=1/2$. We likewise define $\tilde T=T/m$ and $\tilde\eta=\eta/m$, so that $H/T=\mathcal H/\tilde T$. In what follows, we suppress the tildes on dimensionless quantities.

In three spatial dimensions, thermal fluctuations generate ultraviolet divergences that require counterterms for the linear and quadratic terms in the potential~\cite{Borrill:1997,Aarts:1997,Cassol:2012,GouldScalar2021}. We distinguish the bare lattice potential $V_{\lat}$ from the renormalized continuum potential $V_R$ by writing
\[
 V_X(\phi)=h_X\phi+A_X\phi^2 +\frac{g}{3}\phi^3+\frac{\lambda}{4}\phi^4, \qquad X=\lat,R .
\]
In the matching prescription adopted here, the two potentials share the same cubic and quartic couplings. The relations between $(h_{\lat},A_{\lat})$ and $(h_R,A_R)$ are given in Section~\ref{sec:matching}. For the temperature and damping scans, we use the reference potential as the bare lattice potential, with $h_{\lat}=0$ and $A_{\lat}=1/2$.

\begin{figure}[t]
 \centering
 \includegraphics[width=0.6\linewidth]{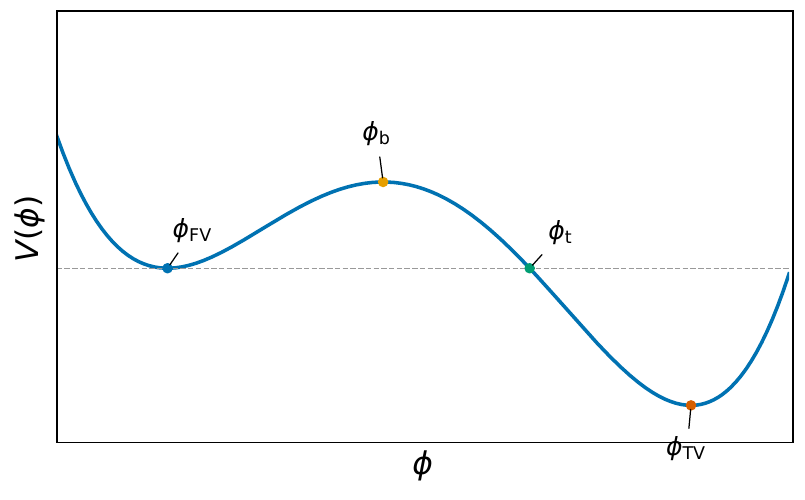}
 \caption{Schematic asymmetric quartic potential with a false-vacuum minimum $\phi_{\FV}$, a barrier maximum $\phi_{\rm b}$, the equal-potential turning point $\phi_{\rm t}$ and the stable minimum $\phi_{\TV}$.}
 \label{fig:potential}
\end{figure}

For a bare lattice potential of the form illustrated in Figure~\ref{fig:potential}, we denote the metastable minimum, barrier top and stable minimum by $\phi_{\FV}$, $\phi_{\rm b}$ and $\phi_{\TV}$, respectively. We define the \emph{turning point} on the far side of the barrier by
\begin{equation}
 V_{\lat}(\phi_{\rm t})=V_{\lat}(\phi_{\FV}),\qquad \phi_{\rm b}<\phi_{\rm t}<\phi_{\TV}.
 \label{eq:turning-point}
\end{equation}
These characteristic field values are determined separately at each lattice spacing and enter the cluster criterion described in Section~\ref{sec:observables}.

We discretize space on a periodic cubic lattice with $N^3$ sites, spacing $\Delta x$ and volume $\vol=(N\Delta x)^3$. Using nearest-neighbour differences for the spatial derivatives, we obtain the lattice Hamiltonian
\begin{equation}
 \mathcal H_{\lat}=(\Delta x)^3\sum_{\bm n}\left[\frac12\pi_{\bm n}^2 +\frac1{2(\Delta x)^2}\sum_{j=1}^3 (\phi_{\bm n+\hat\jmath}-\phi_{\bm n})^2 +V_{\lat}(\phi_{\bm n})\right].
 \label{eq:lattice-hamiltonian}
\end{equation}

The corresponding nearest-neighbour lattice Laplacian is
\begin{equation}
 (\nabla_{\lat}^2\phi)_{\bm n} =\frac{1}{(\Delta x)^2}\sum_{j=1}^3 \big(\phi_{\bm n+\hat\jmath}-2\phi_{\bm n} +\phi_{\bm n-\hat\jmath}\big).
 \label{eq:lattice-laplacian}
\end{equation}

We use $\pi_{\bm n}=\partial_t\phi_{\bm n}$ throughout. The canonical momentum conjugate to $\phi_{\bm n}$ is $p_{\bm n}=(\Delta x)^3\pi_{\bm n}$. Consequently, the thermal variance of $\pi_{\bm n}$ is $T/(\Delta x)^3$.

For dynamics in contact with a heat bath we adopt the Langevin equation~\cite{Kramers:1940zz,Langer:1969bc,Berera:2019,Cassol:2012},
\begin{equation}
 \partial_t\pi_{\bm n} =(\nabla_{\lat}^2\phi)_{\bm n} -V_{\lat}'(\phi_{\bm n}) -\eta\pi_{\bm n}+\xi_{\bm n}(t),
 \label{eq:discrete-langevin}
\end{equation}
where
\begin{equation}
 \langle\xi_{\bm n}(t)\rangle=0,\qquad
 \langle\xi_{\bm n}(t)\xi_{\bm m}(t')\rangle =\frac{2\eta T}{(\Delta x)^3} \delta_{\bm n\bm m}\delta(t-t').
 \label{eq:lattice-fdt}
\end{equation}

The factor $(\Delta x)^{-3}$ follows from the discretization of the spatial delta function. The fluctuation--dissipation relation in Eq.~\eqref{eq:lattice-fdt} ensures that the Gibbs distribution $\rho_{\rm eq}\propto\exp[-\mathcal H_{\lat}/T]$ is stationary under Langevin evolution. This distribution includes both phases, whereas the metastable thermal ensemble relevant to vacuum decay is restricted to the false-vacuum basin~\cite{Hirvonen:2026prl,Gould:2026dynamics}.

Time evolution is performed with a symmetric BAOAB splitting of the force ($B$), drift ($A$), and Ornstein--Uhlenbeck ($O$) operators~\cite{Leimkuhler:2013baoab,Leimkuhler:2013sampling}. Appendix~\ref{app:cluster-implementation} gives the full BAOAB update. Section~\ref{sec:results-langevin} specifies the time step and initial conditions.

\subsection{Metastable thermal ensembles and Hamiltonian evolution}
\label{sec:metastable-ensembles}

For an independent comparison with Langevin dynamics, we also prepare metastable thermal field configurations nonperturbatively and subsequently evolve them without damping or external noise. We decompose the lattice Hamiltonian into its configurational and kinetic parts,
\begin{equation}
 \mathcal H_{\lat}[\phi,\pi] =
 \mathcal U_{\lat}[\phi] +\frac{(\Delta x)^3}{2}\sum_{\bm n}\pi_{\bm n}^2.
 \label{eq:configurational-energy}
\end{equation}

Integrating over the Gaussian momenta gives the field weight $\exp[-\mathcal U_{\lat}[\phi]/T]$. To express this weight in terms of a three-dimensional Euclidean action with a canonically normalized gradient term, we introduce the field $\varphi_3=\phi/\sqrt T$. The resulting static action and the corresponding potentials are
\begin{align}
 S_{3,\lat}[\varphi_3] &=\frac{\mathcal U_{\lat}[\sqrt T\,\varphi_3]}{T}
 =(\Delta x)^3\sum_{\bm n}\left[ \frac12\sum_{j=1}^3\left( \frac{\varphi_{3,\bm n+\hat\jmath}-\varphi_{3,\bm n}} {\Delta x}\right)^2 +V_{3,\lat}(\varphi_{3,\bm n})\right],
 \label{eq:static-normalization}\\
 V_{3,X}(\varphi_3) &=\frac{V_X(\sqrt T\,\varphi_3)}{T}
 =\frac{h_X}{\sqrt T}\varphi_3+A_X\varphi_3^2 +\frac{g\sqrt T}{3}\varphi_3^3 +\frac{\lambda T}{4}\varphi_3^4,
 \qquad X=\lat,R .
 \label{eq:bare-thermal-potential}
\end{align}

The change of variables has a constant Jacobian. We use $\phi$ for the real-time evolution and the cluster thresholds, and $\varphi_3$ for the continuum calculations in Section~\ref{sec:matching}. A three-dimensional action of this form also arises upon integrating out the nonzero Matsubara modes of a high-temperature quantum field theory~\cite{Braaten:1995,Kajantie:1996dr,GouldScalar2021,GouldHirvonen2021}.

To sample the metastable thermal ensemble, we combine hybrid Monte Carlo (HMC) proposals~\cite{Duane:1987hmc} with a restriction to metastable configurations, following the general strategy of Ref.~\cite{Hirvonen:2026prl}. In their $(1+1)$-dimensional study, Hirvonen and Gould classified configurations according to the minimum of the bare potential reached under deterministic gradient flow. This procedure removes thermal fluctuations, whose ultraviolet contributions are particularly important in three spatial dimensions. We therefore supplement the gradient flow with thermal noise satisfying the fluctuation--dissipation relation. This makes the classification of a given configuration probabilistic.

To distinguish the two phases, we introduce a collective variable $S[\phi]$, defined as the maximum displacement of the spatially smoothed field from the false-vacuum minimum towards the true vacuum. Two thresholds $S_A<S_B$ define the stopping regions associated with the metastable and stable phases,
\begin{equation}
 A=\{\phi:S[\phi]\le S_A\},\qquad
 B=\{\phi:S[\phi]\ge S_B\}.
 \label{eq:aux-basins}
\end{equation}

Starting from a field configuration $\phi$, we define the probability of reaching $A$ before $B$ under the auxiliary stochastic evolution as
\begin{equation}
 q_A^{\rm aux}[\phi] =\Pr_{\rm aux}(\tau_A<\tau_B\mid\phi),
 \label{eq:aux-return}
\end{equation}
where $\tau_A$ and $\tau_B$ are the first hitting times of the two regions.
The auxiliary evolution follows an overdamped Langevin equation,
\begin{equation}
 \partial_s\phi_{\bm n} =-\frac{1}{(\Delta x)^3} \frac{\partial\mathcal U_{\lat}}{\partial\phi_{\bm n}} +\zeta_{\bm n}(s),\qquad
 \langle\zeta_{\bm n}(s)\zeta_{\bm m}(s')\rangle =\frac{2T}{(\Delta x)^3} \delta_{\bm n\bm m}\delta(s-s').
 \label{eq:aux-stochastic}
\end{equation}

Here $s$ denotes the auxiliary time and $\zeta_{\bm n}$ is Gaussian white noise with zero mean. In the absence of stopping conditions, the stationary distribution of this dynamics is proportional to $\exp[-\mathcal U_{\lat}/T]$.

The return probability $q_A^{\rm aux}$ is a committor associated with the chosen auxiliary dynamics and stopping regions~\cite{Bolhuis:2002,EVandenEijnden:2006}. It satisfies $q_A^{\rm aux}=1$ on $A$ and $q_A^{\rm aux}=0$ on $B$.
While the committor for physical bubble growth depends on the real-time dynamics and, for inertial evolution, on the initial momenta~\cite{Dutka:2026jhep}, the auxiliary committor depends only on the initial field configuration for a fixed auxiliary process. We use it to define the metastable ensemble.

Weighting each configuration by its return probability gives the \emph{softly restricted} metastable distribution,
\begin{equation}
 \rho_{\rm soft}[\phi] \propto \ee^{-\mathcal U_{\lat}[\phi]/T}q_A^{\rm aux}[\phi].
 \label{eq:soft-ensemble}
\end{equation}

To preserve the relative Boltzmann weights within the metastable region, we define a \emph{hard} restriction by requiring $q_A^{\rm aux}>1/2$,
\begin{equation}
 \rho_{\rm hard}[\phi] \propto \ee^{-\mathcal U_{\lat}[\phi]/T} \bm 1\!\left[q_A^{\rm aux}[\phi]>\frac12\right].
 \label{eq:hard-ensemble}
\end{equation}

The hard-restricted ensemble can be obtained from the soft ensemble by retaining configurations with probability
\begin{equation}
 p_{\rm keep}(\phi)=\frac{1}{2q_A^{\rm aux}[\phi]}, \qquad q_A^{\rm aux}[\phi]>\frac12,
 \label{eq:hard-acceptance}
\end{equation}

and discarding all other configurations. For an exactly known return probability, this procedure gives $\rho_{\rm soft}p_{\rm keep}\propto\rho_{\rm hard}$.
In practice, we estimate the return probability from a finite number of auxiliary trajectories, yielding an approximately hard-restricted ensemble. Section~\ref{sec:results-metastable-ensembles} describes the sampling procedure and the numerical parameters used in the preparation. A detailed-balance proof is given in Appendix~\ref{app:hmc-soft-balance}.

The fictitious momenta used in the HMC updates are discarded after sampling. For each retained field configuration, we independently draw the physical initial momenta from the thermal distribution,
\begin{equation}
 \pi_{\bm n}(0)\sim \mathcal N\!\left(0,\frac{T}{(\Delta x)^3}\right).
 \label{eq:thermal-momenta}
\end{equation}

The subsequent Hamiltonian evolution obeys
\begin{equation}
 \partial_t\pi_{\bm n}
 =(\nabla_{\lat}^2\phi)_{\bm n}
 -V_{\lat}'(\phi_{\bm n}).
 \label{eq:hamiltonian-evolution}
\end{equation}

We integrate the equations of motion using a fourth-order symplectic Forest--Ruth integrator~\cite{Forest:1990symplectic,Yoshida:1990} and monitor the conservation of $\mathcal H_{\lat}$ throughout the evolution.

\section{Real-time observables and decay event identification}
\label{sec:observables}


A local excursion towards the true vacuum need not develop into a growing bubble: it may instead recede into the metastable background~\cite{Valls:1990,Gleiser:1991subcritical}. The importance of subsequent evolution is also reflected in re-crossing corrections to thermal nucleation rates~\cite{Moore:2001af,Gould:2026dynamics}. We therefore supplement spatial threshold crossings with a finite-time growth test.
Even after a local cluster passes this test, the conversion of a substantial fraction of the system requires further expansion and may involve additional clusters and mergers. To resolve these stages, we measure connected-cluster survival, global first-passage survival and the instantaneous false-vacuum fraction on the same trajectories. Together, these observables distinguish the emergence of a persistent local cluster from the subsequent progress of phase conversion.

\subsection{Connected clusters, reference scales and growth confirmation}
\label{sec:excursion-components}
\label{sec:lineage}


Measurements are performed at times $t_j=j\delta t_{\rm m}$, with $\delta t_{\rm m}=n_{\rm m}\Delta t$. The cluster size and growth requirements select spatially extended, persistent domains from local thermal excursions. Taking the true vacuum to lie on the positive field side, we define the excursion set at a field threshold $\phi_{\rm th}$ as
\begin{equation}
 \mathcal E(t_j;\phi_{\rm th}) =\{\bm n:\phi_{\bm n}(t_j)>\phi_{\rm th}\}.
 \label{eq:excursion-set}
\end{equation}

The barrier top and the equal-potential turning point defined in Section~\ref{sec:lattice-dynamics} provide reference choices for this threshold.
We decompose $\mathcal E$ into maximal connected components $C_a(t_j)$ using 18-neighbor adjacency: six face-sharing and twelve edge-sharing neighbors, with all connections evaluated periodically. The occupied volume and its equivalent radius are
\begin{equation}
 \vol_a(t_j)=(\Delta x)^3|C_a(t_j)|,\qquad
 R_a^{\rm(eq)}(t_j)= \left[\frac{3\vol_a(t_j)}{4\pi}\right]^{1/3}.
 \label{eq:cluster-volume}
\end{equation}

The equivalent radius characterizes the occupied volume without assuming a spherical shape. To calibrate the size criterion, we apply the same field threshold to a reference critical bubble profile. We obtain this profile in the spherically symmetric approximation, using the same potential parameters as in the lattice simulations,
\begin{equation}
 \frac{\dd^2\phi_\star}{\dd r^2} +\frac{2}{r}\frac{\dd\phi_\star}{\dd r} =V_{\lat}'(\phi_\star),\qquad
 \phi_\star'(0)=0,\qquad
 \phi_\star(r\to\infty)=\phi_{\FV}.
 \label{eq:reference-bounce}
\end{equation}
This is the usual $O(3)$ saddle associated with thermal activation
\cite{Langer:1969bc,Linde:1983,Strumia:1999consistent}.


For a bubble with a finite wall thickness, the bubble radius depends on the convention used to define the wall position, for example, the location where the field reaches the midpoint between the two vacuum values or where the radial field gradient has its largest magnitude~\cite{Megevand:2023}. Our connected component measurement instead counts only the region where the field exceeds $\phi_{\rm th}$. We therefore use the corresponding volume of the reference profile,
\begin{equation}
 \vol_\star(\phi_{\rm th}) =4\pi\int_0^\infty r^2 \bm 1[\phi_\star(r)>\phi_{\rm th}]\,\dd r, \qquad
 R_\star(\phi_{\rm th}) =\left[\frac{3\vol_\star(\phi_{\rm th})}{4\pi}\right]^{1/3}.
 \label{eq:reference-core-volume}
\end{equation}

\begin{figure}[t]
 \centering
 \includegraphics[width=0.6\linewidth]{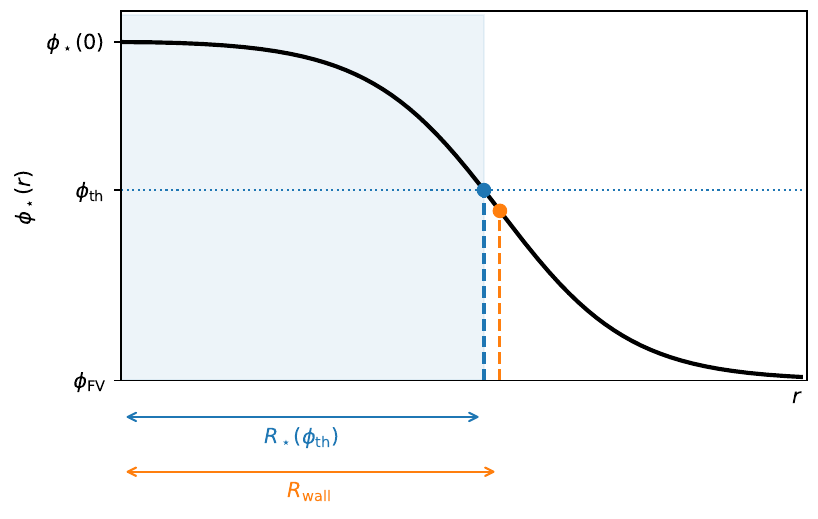}
 \caption{Reference critical bubble profile and two radius conventions. The threshold radius $R_\star(\phi_{\rm th})$ encloses the region with $\phi_\star>\phi_{\rm th}$, whereas the wall radius $R_{\rm wall}$ is defined by the maximum of $|\dd\phi_\star/\dd r|$. The shaded interval indicates the radial extent of the threshold-selected core.}
 \label{fig:c b profile schematic}
\end{figure}

For a monotonically decreasing profile and $\phi_{\FV}<\phi_{\rm th}<\phi_\star(0)$, $R_\star$ is determined by $\phi_\star(R_\star)=\phi_{\rm th}$ and is obtained by interpolation along the numerical profile. In particular, the choice $\phi_{\rm th}=\phi_{\rm t}$ selects the interior region above the equal-potential turning point. A schematic diagram is shown in Figure~\ref{fig:c b profile schematic}.

This construction compares the measured cluster volume with the volume that the same threshold would select from the reference critical bubble. For the reference profile in continuous space, applying the same threshold gives $\vol_a/\vol_\star(\phi_{\rm th})=1$. On the lattice, site counting introduces discretization effects. Using a threshold-independent wall radius would not preserve this normalization, since changing $\phi_{\rm th}$ changes the counted region even when the underlying profile is unchanged. The resulting scale sets the cluster size threshold, while subsequent growth determines whether the cluster is confirmed. The bare-potential saddle is used here as a reference and is not assumed to coincide with the thermally renormalized critical configuration.

For a dimensionless size factor $c_L$, we define the nominal radius threshold $L_c=c_LR_\star$, corresponding to the occupied volume $c_L^3\vol_\star$. A component reaching this scale can initiate a candidate history, subject to upper-size and localization cuts that exclude configurations already spanning a substantial part of the box. The integer cuts and their implementation are specified in Appendix~\ref{app:cluster-implementation}.

We associate each candidate with a \emph{lineage}: a history label passed to subsequent clusters through spatial overlap. This associates an entry event with its subsequent growth while allowing clusters to merge or split. A new lineage is created only when an eligible cluster has no active inherited label. We denote its entry time by $\tau_{{\rm cross},\ell}$ and its entry size by $n_{\ell,0}$. Its current size is
\begin{equation}
 n_\ell(t_j)=\sum_{a\in\mathcal D_\ell(t_j)}|C_a(t_j)|,
 \label{eq:lineage-size}
\end{equation}

where $\mathcal D_\ell(t_j)$ contains its distinct retained descendant components. Different lineages can share a component after a merger, so their sizes are not additive and do not count independent bubbles.
Reaching the entry size does not by itself establish subsequent growth. We therefore require a candidate lineage to remain active for a minimum waiting time and to exhibit a net increase in size before it is confirmed. The waiting time is calibrated using the unstable mode of the reference saddle. For its negative eigenvalue $\lambda_-<0$, we define
\begin{equation}
 \kappa_\eta=\sqrt{|\lambda_-|+\frac{\eta^2}{4}}-\frac{\eta}{2}, \qquad
 \tau_{\rm hold}=\frac{c_\tau}{\kappa_\eta},
 \label{eq:confirmation-timescale}
\end{equation}

where $\kappa_\eta$ is the linear growth rate along the unstable mode of the reference saddle~\cite{Langer:1969bc,Berera:2019}, and $c_\tau>0$ sets the waiting time in units of the linear instability time. Hamiltonian evolution uses $\eta=0$ with the same geometric and tracking rules.

An active lineage $\ell$ is confirmed at the first measurement time $t_j$ at which it has a current descendant and satisfies
\begin{equation}
 t_j-\tau_{{\rm cross},\ell}\ge\tau_{\rm hold},\qquad
 n_\ell(t_j)\ge g_{\rm grow}\,n_{\ell,0}.
 \label{eq:cluster-confirmation}
\end{equation}

Here $g_{\rm grow}>1$ specifies the required growth relative to the actual entry size. The size need not remain above the entry threshold throughout the waiting period. Temporary decreases and brief losses are allowed within the tracking tolerances given in Appendix~\ref{app:cluster-implementation}. We use the reference instability time to set the minimum waiting time; the actual confirmation delay can be longer.

For each trajectory $i$, we record the first confirmation event and denote the selected lineage by $\ell_i$. If several lineages qualify at the same measurement time, we select the one with the earliest entry time. If their entry times are also equal, we select the lineage with the smallest index.

We summarize the event times across trajectories using survival curves. For an event definition $X$, the survival probability is the probability that the event has not occurred by time $t$. Its empirical estimate is the fraction of trajectories whose recorded event times are later than $t$~\cite{Kaplan:1958}:
\begin{equation}
 P_X(t;H) =\frac{1}{M}\sum_{i=1}^{M} \bm 1[\tau_i^X(H)>t], \qquad 0\le t\le H,
 \label{eq:survival-estimator}
\end{equation}


Here $M$ is the number of trajectories, all observed up to the same final time $H$. We apply this estimator to the cluster entry and confirmation times, and to the global-conversion time defined below. If no event of the chosen type is recorded for trajectory $i$ by time $H$, we set its recorded event time $\tau_i^X(H)=+\infty$. This keeps the trajectory in the surviving fraction throughout the observation period.
For the cluster-crossing survival curve, we use the entry time of the lineage selected at the first confirmation event, $\tau_i^{\rm cl,cross}=\tau_{{\rm cross},\ell_i}$. This entry time is included only if confirmation occurs by $H$. Entries of other candidates are not counted in this curve. A candidate that has not been confirmed by the end of the run may still be confirmed later.

To compare cluster growth across trajectories, we measure time from cluster crossing, $u=t-\tau_i^{\rm cl,cross}$.
Up to and including confirmation, the occupied volume of the selected lineage is
\begin{equation}
 \vol_{\ell_i}(u)
 =(\Delta x)^3 n_{\ell_i}
 \bigl(\tau_i^{\rm cl,cross}+u\bigr).
 \label{eq:event-aligned-growth}
\end{equation}

At each $u$, we include only trajectories for which the selected lineage has a recorded descendant. The occupied volume can increase through both expansion and mergers.
After confirmation, we monitor the volume of the largest cluster, $\vol_{\max}(t)=(\Delta x)^3 \max_a|C_a(t)|$, and the total occupied volume during subsequent conversion.
The ratio of these two quantities is the fraction of occupied sites belonging to the largest cluster. A value close to one indicates that most occupied sites belong to a single cluster, whereas a smaller value indicates that they are distributed among multiple clusters. The largest cluster is identified separately at each measurement time, without continuing the tracking of the selected lineage.

\subsection{Global conversion, phase fractions and decay rate}
\label{sec:three-observables}
\label{sec:hazard}

Global conversion is defined through the spatially averaged field,
\begin{equation}
 \overline\phi_i(t)=\frac{1}{N^3}\sum_{\bm n}\phi_{i,\bm n}(t).
 \label{eq:spatial-mean}
\end{equation}
The first measurement with $\overline\phi_i\ge\phi_{\rm t}$ defines $\tau_i^{\rm glob}$. This time is recorded once, and the survival probability is constructed using Eq.~\eqref{eq:survival-estimator}. Whereas the cluster criterion identifies a localized configuration that subsequently grows, global conversion reflects the collective evolution of the field throughout the volume.

For trajectories with both events recorded, we define the conversion delay
\begin{equation}
 \Delta\tau_i^{\rm conv}=\tau_i^{\rm glob}-\tau_i^{\rm cl,cross}.
 \label{eq:growth-delay}
\end{equation}

Its distribution measures the variation in the elapsed time between local detection and global conversion. We relate these delays to the crossing-aligned cluster volumes defined above and to field slices taken at crossing, confirmation and global conversion. Delay distributions use trajectories with both events observed. The two event definitions are applied independently and do not impose their temporal ordering.

The instantaneous false-vacuum fraction measures the spatial progress of the transition:
\begin{equation}
 f_{\FV}(t)=\frac{1}{MN^3}\sum_{i=1}^{M}\sum_{\bm n}  \bm 1[\phi_{i,\bm n}(t)<\phi_{\rm t}].
 \label{eq:false-vacuum-fraction}
\end{equation}
The threshold is applied to individual sites at each measurement. Thus a trajectory can contain both converted and unconverted regions, and sites can return below the threshold. This spatial fraction complements the first-event survival probabilities.

The Kolmogorov--Johnson--Mehl--Avrami (KJMA) description relates the untransformed volume fraction to nucleation and growth~\cite{Kolmogorov:1937,JohnsonMehl:1939,Avrami:1939,Avrami:1940}. In three dimensions, homogeneous continuous nucleation at a constant rate per unit volume $\gamma_{\rm frac}$ and spherical growth at constant radial speed $v$ give
\begin{equation}
 f_{\FV}(t)\simeq\exp\!\left[-\frac{\pi}{3}\gamma_{\rm frac}v^3(t-t_0)^4\right].
 \label{eq:kjma-reference}
\end{equation}
Here the system starts untransformed at $t_0$, and initial bubble radii and finite-box effects are neglected. The measured threshold fraction approximates the untransformed volume when bulk fluctuations rarely cross the threshold. The coefficient in this expression determines the product $\gamma_{\rm frac}v^3$; an independent wall-speed measurement is needed to separate nucleation from growth~\cite{Enqvist:1992,Ramos:1999}.

For a first-event survival probability, the logarithmic slope defines the rate per unit box volume,
\begin{equation}
 \gamma_X(t)=-\frac{1}{\vol}\frac{\dd\ln P_X(t)}{\dd t},
 \qquad \vol=(N\Delta x)^3.
 \label{eq:volume-hazard}
\end{equation}
Over a selected time interval, we assume an exponential survival probability, so that $\ln P_X(t)$ has a constant slope $-\vol\gamma_X$. We estimate the rate by maximum likelihood from the number of events and the total time that trajectories remain undecayed within the interval~\cite{Epstein:1960}. Trajectories that remain undecayed at the end of the interval also contribute to this observation time. Comparing the crossing and global rates shows how the decay statistics differ between the appearance of a growing local cluster and global conversion~\cite{Wang:2026prd}.

\section{Thermal decay under Langevin dynamics}
\label{sec:results}
\label{sec:results-langevin}

We first examine how temperature and damping affect the appearance of a growing local cluster and its subsequent evolution towards global conversion. The two stages are characterized by the cluster-crossing survival probability and the time from cluster crossing to global conversion. Their comparison distinguishes changes in the waiting time for a local event from changes in the subsequent conversion process.

For the temperature and damping scans we fix the coefficients of $V_{\lat}$ to
\begin{equation}
 h_{\lat}=0,\qquad A_{\lat}=\frac12,\qquad
 g=-1.39957119,\qquad \lambda=0.372304704.
 \label{eq:results-potential}
\end{equation}
The Langevin and Hamiltonian parameter scans use a periodic lattice with $N^3=64^3$ sites, spacing $\Delta x=0.75$, and volume $\vol=48^3$. The integration step is $\Delta t=0.01$, and cluster measurements are separated by $\delta t_{\rm m}=0.05$. Each Langevin parameter point contains $512$ trajectories. The temperature scan covers $T=0.740,0.745,0.750,0.755,0.760$ at $\eta=0.5$; the damping scan covers $\eta=0.1,0.5,1.0$ at $T=0.750$.

The field threshold is chosen at the equal-potential turning point, $\phi_{\rm th}\simeq\phi_{\rm t}$. The reference saddle gives $R_\star\simeq4.885$ and $\lambda_-\simeq-0.07515$. Unless otherwise stated, we use $c_L=c_\tau=1$ and $g_{\rm grow}=1.5$. The remaining tracking parameters are specified in Appendix~\ref{app:cluster-implementation}.
For the present ensembles, confirmation occurs at the earliest time permitted by the verification criterion. The confirmation survival curves are therefore shifted copies of the crossing curves. We consequently focus on cluster crossing and global conversion in the main comparison.

\subsection{Temperature dependence of cluster formation and conversion}
\label{sec:results-temperature}
\label{sec:results-relaxation}

\begin{figure}[htp]
  \centering
  \IfFileExists{figures/thermalization_vs_decay_T0.74.pdf}{\includegraphics[width=0.47\linewidth]{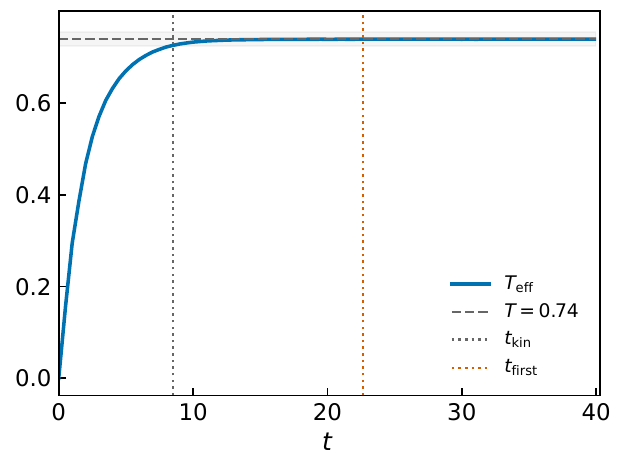}}{\includegraphics[width=0.47\linewidth]{thermalization_vs_decay_T0.74.png}}
  \IfFileExists{figures/thermalization_vs_decay_T0.76.pdf}{\includegraphics[width=0.47\linewidth]{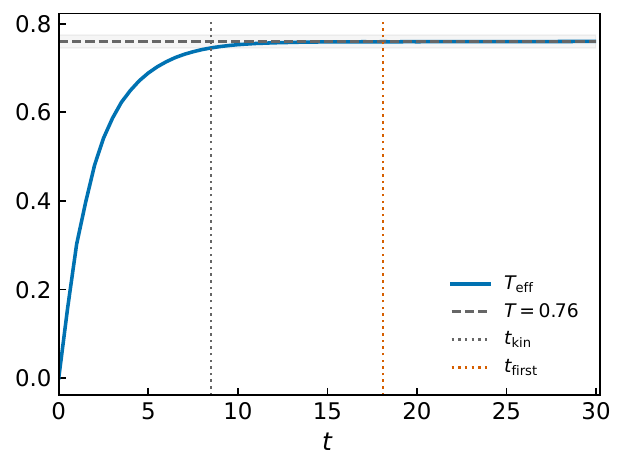}}{\includegraphics[width=0.47\linewidth]{thermalization_vs_decay_T0.76.png}}
  \caption{Effective temperature inferred from the kinetic energy, at $T=0.740$ (left) and $0.760$ (right).}
  \label{fig:kinetic Tem}
\end{figure}

The Langevin trajectories start from $\phi_{\bm n}=\pi_{\bm n}=0$, with the bath switched on at $t=0$. We follow the initial relaxation through the effective temperature inferred from the mean kinetic energy,
\begin{equation}
 T_{\rm eff}(t)=\frac{(\Delta x)^3}{MN^3}
       \sum_{i=1}^{M}\sum_{\bm n}\pi_{i,\bm n}(t)^2,
 \label{eq:results-kinetic-temperature}
\end{equation}
where the average is taken over all lattice sites and trajectories. At equilibrium, $T_{\rm eff}=T$. At $\eta=0.5$, $T_{\rm eff}$ enters and remains within $2\%$ of $T$ for at least five time units from $t_{\rm kin}=8.5$, at all five temperatures. The first recorded cluster crossings occur between $t_{\rm first}=18.10$ and $22.90$. Figure~\ref{fig:kinetic Tem} shows the kinetic relaxation at the two endpoint temperatures. In both cases, the mean kinetic energy approaches its thermal value before the first recorded cluster crossing. To resolve how this relaxation depends on spatial scale, we also examine the momentum spectrum~\cite{Destri:2006}.

\begin{figure}[htp]
\centering
\includegraphics[width=.47\linewidth]{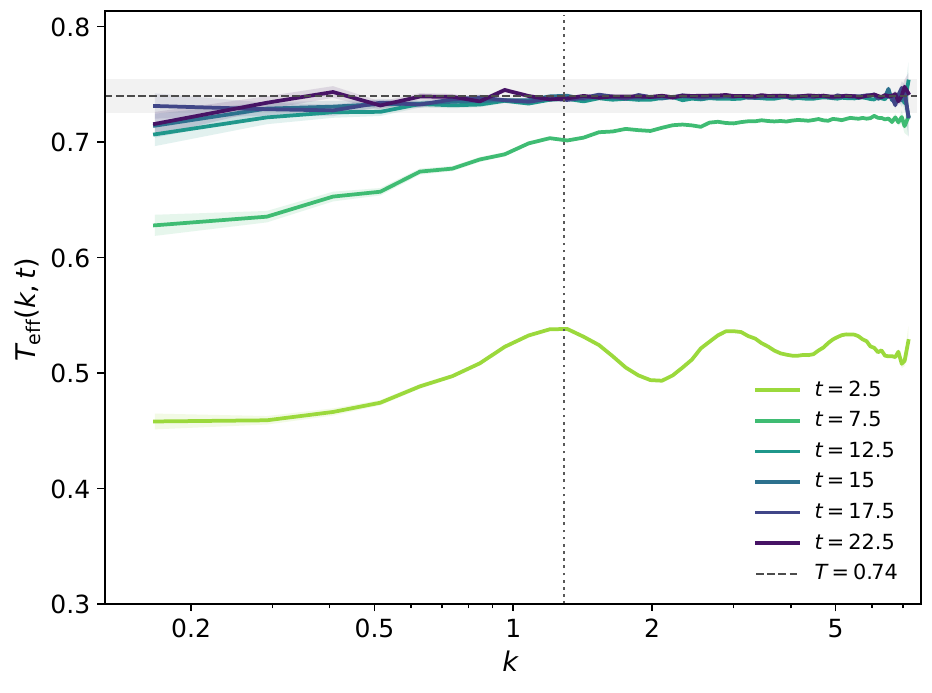}\hfill
\includegraphics[width=.47\linewidth]{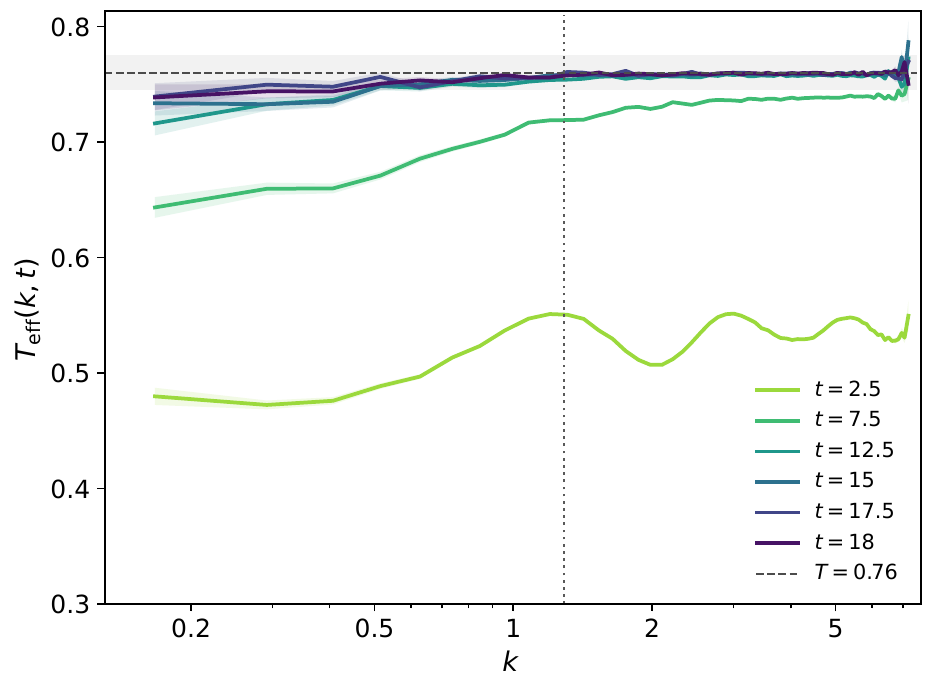}
\caption{Momentum-mode effective temperatures at $T=0.740$ (left) and $0.760$ (right), with $\eta=0.5$. Each curve averages over all 512 trajectories; coloured bands show one standard error over trajectories. The horizontal dashed line is the bath temperature, and the grey band spans $\pm2\%$. The vertical dotted line marks $k=2\pi/R_\star$. All displayed times precede the first recorded crossing.}
\label{fig:langevin-mode-relaxation}
\end{figure}

For a Fourier shell $b$ containing $n_b$ modes, we define
\begin{equation}
 T_{\rm eff}(b,t)=\frac{(\Delta x)^3}{M N^3 n_b}
 \sum_{i=1}^M\sum_{\bm k\in b}|\widetilde\pi_i(\bm k,t)|^2,
 \qquad \widetilde\pi_i(\bm k,t)=\sum_{\bm n}\pi_{i,\bm n}(t)e^{-\mathrm i\bm k\cdot\bm n\Delta x}.
 \label{eq:mode-kinetic-temperature}
\end{equation}
At equilibrium, this quantity equals $T$ in every shell. Figure~\ref{fig:langevin-mode-relaxation} shows that short-wavelength modes approach the bath temperature earlier, while the lowest wave numbers relax more slowly. The spatially averaged kinetic energy is dominated by the more numerous short-wavelength modes, which explains why its approach to $T$ occurs earlier than relaxation across the full spectrum. Scale-dependent relaxation is also relevant in real-time studies of thermal vacuum decay~\cite{Pirvu:2024jhep,Pirvu:2024thermal,Pirvu:2024noneq}.

By the last displayed times before the first crossing, the spectra are close to the bath temperature over most of the measured wave-number range, with small deviations remaining at the lowest wave numbers. Thus, the spatially averaged kinetic energy approaches its equilibrium value before the longest-wavelength modes have fully relaxed.

\begin{figure}[htp]
\centering
\includegraphics[width=0.47\linewidth]{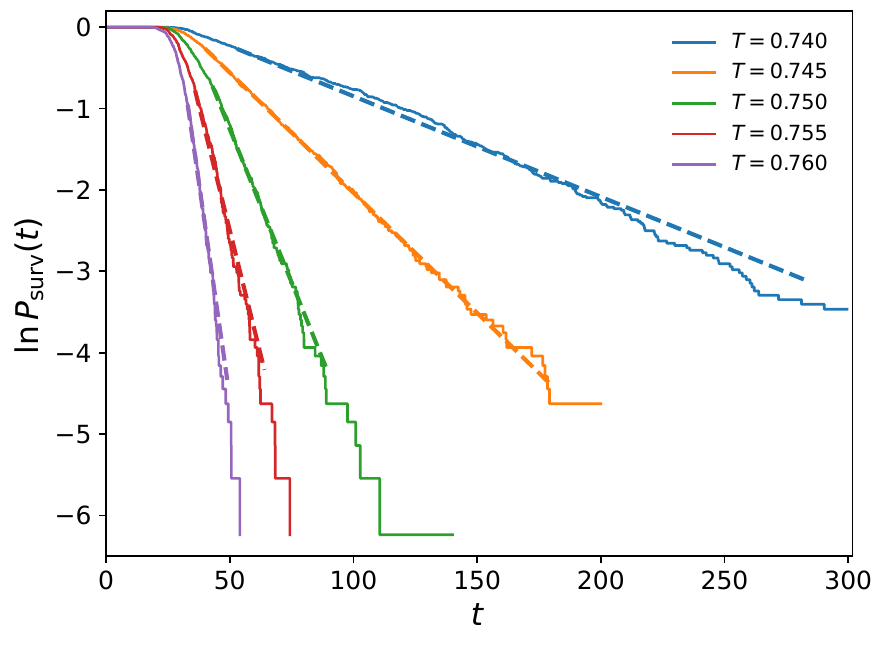}
\includegraphics[width=0.47\linewidth]{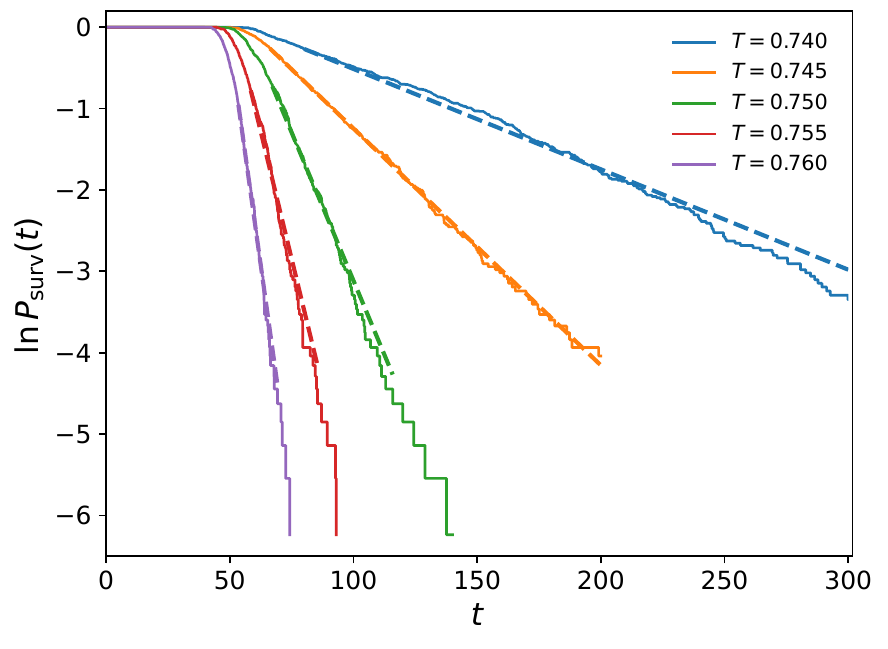}
\caption{Cluster-crossing (left) and global-conversion (right) log-survival probabilities at $\eta=0.5$. Solid lines show the measured curves over the available observation times. Dashed lines show the fitted exponential decay within the selected intervals.
}
\label{fig:results-temperature-survival}
\end{figure}

Figure~\ref{fig:results-temperature-survival} shows the cluster-crossing and global-conversion survival probabilities. Both decay more rapidly as the temperature increases. At each temperature, we select an approximately linear interval of the cluster-crossing log-survival curve and match the global-conversion interval to the corresponding survival probabilities. The fitting intervals are listed in Appendix~\ref{app:event-time-fits}. The extracted rates characterize these selected intervals.

\begin{table}[htbp]
\centering\small
\begin{tabular}{@{}cccc@{}}\toprule
$T$ & Crossing & Global conversion & Spatial fraction \\
\midrule
0.740 & $1.118\ [1.009,1.235]$ & $1.115\ [1.006,1.232]$ & $0.994\ [0.994,0.994]$ \\
0.745 & $2.671\ [2.415,2.946]$ & $2.632\ [2.378,2.904]$ & $2.643\ [2.633,2.684]$ \\
0.750 & $6.809\ [5.988,7.701]$ & $6.586\ [5.791,7.451]$ & $5.958\ [5.704,6.136]$ \\
0.755 & $11.082\ [9.711,12.577]$ & $11.323\ [9.922,12.851]$ & $11.891\ [9.955,14.332]$ \\
0.760 & $19.099\ [16.523,21.930]$ & $19.722\ [17.062,22.644]$ & $25.314\ [22.964,29.108]$ \\
\bottomrule\end{tabular}
\caption{Langevin rates at fixed damping $\eta=0.5$. Entries give $10^7\Gamma/\vol$. Brackets in the first two rate columns give $95\%$ likelihood intervals. In the last column they give the range obtained by refitting at the smallest and largest retained trajectory-mean speeds.}
\label{tab:results-local-rates}
\end{table}

\begin{figure}[htp]
\centering
\includegraphics[width=0.7\linewidth]{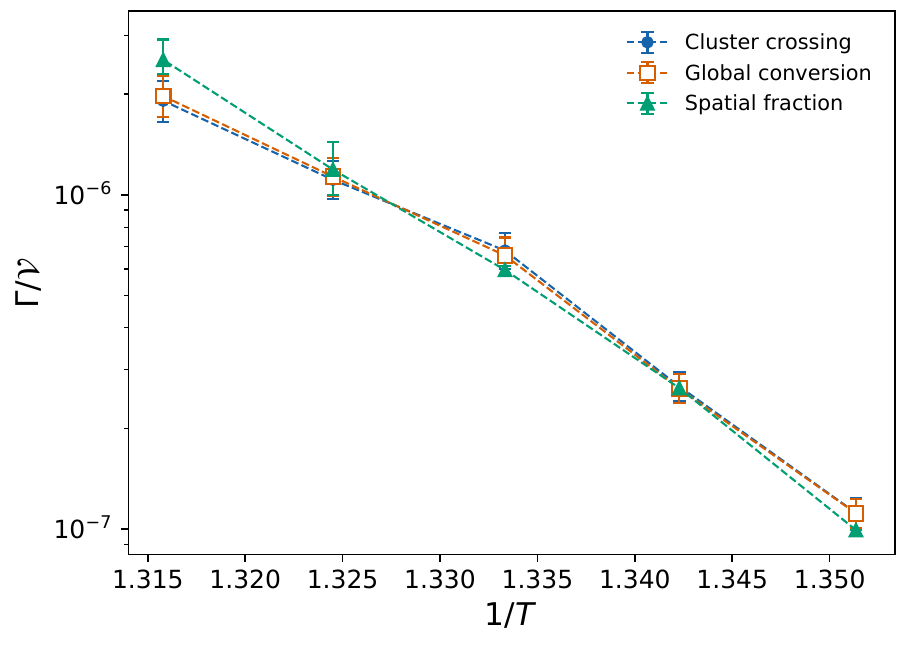}
\caption{Volume-normalized rates versus inverse temperature at $\eta=0.5$, from cluster crossing, global conversion and the spatial fraction. Crossing and global bars show the $95\%$ likelihood intervals in Table~\ref{tab:results-local-rates}. Fraction bars show the variation of $\gamma_{\rm frac}$ when the growth speed is varied over the range of retained trajectory means.
}
\label{fig:results-temperature-rates}
\end{figure}

The rates in Table~\ref{tab:results-local-rates} show a strong temperature dependence for both event definitions.
As shown in Figure~\ref{fig:results-temperature-rates}, the approximately linear dependence of \(\ln(\Gamma/\mathcal V)\) on \(1/T\) is qualitatively consistent with thermally activated decay. In this picture, forming a critical bubble requires an additional free energy \(\Delta F_\star\), giving a suppression factor \(\exp(-\Delta F_\star/T)\)~\cite{Langer:1969bc,Linde:1983,GouldHirvonen2021}. An approximately linear dependence is expected when the temperature dependence of the prefactor and of \(\Delta F_\star\) is sufficiently weak over the range considered. Although the bare potential is fixed in our simulations, thermal fluctuations can affect this free-energy cost. Section~\ref{sec:matching} compares these crossing rates with one-loop estimates from the matched continuum potentials.

Figure~\ref{fig:results-temperature-rates} also includes $\gamma_{\rm frac}$ extracted from the spatial fraction. It shows the same strong temperature response, with a larger value than the first-event rates at the highest temperature. The interface-speed measurements and the relation between these observables are discussed in Section~\ref{sec:results-event-sequence}; the fraction-fit curves are collected in Appendix~\ref{app:fraction-growth}.

\begin{figure}[htp]
\centering
\includegraphics[width=0.7\linewidth]{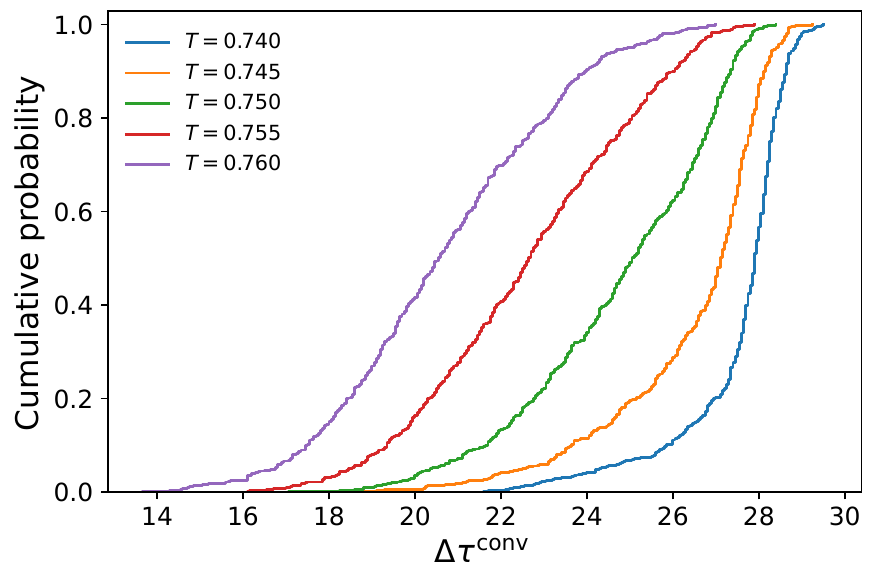}
\caption{Cumulative distributions of $\Delta\tau^{\rm conv}$ at $\eta=0.5$. A value of $0.5$ locates the median delay. In increasing order of temperature, the medians are $27.90$, $27.10$, $25.05$, $22.65$, and $20.55$, from $494$, $503$, $511$, $512$, and $512$ trajectories with both events recorded. These distributions are conditional on observing both events before the end of each run.}
\label{fig:results-temperature-delay}
\end{figure}

The global survival curves are displaced to later times, yet their fitted slopes remain close to those of the cluster-crossing curves. To illustrate this, suppose that every trajectory reaches global conversion a fixed time $D$ after its cluster crossing. Then $P_{\rm glob}(t)=P_{\rm cl,cross}(t-D)$. Where the crossing survival is exponential, shifting its time argument changes its normalization but leaves its logarithmic slope unchanged. The same argument extends to a distribution of delays independent of the crossing time. If $P_{\rm cl,cross}(t-D)$ lies in the exponential regime for the relevant delays, averaging over $D$ changes only the normalization and preserves the logarithmic slope. Figure~\ref{fig:results-temperature-delay} shows the distributions of the conversion delay $\Delta\tau_i^{\rm conv}$ defined in Eq.~\eqref{eq:growth-delay}.

The delay distributions become narrower at lower temperature. Across the scan, the median delay decreases from $27.90$ to $20.55$. To compare this conversion time with the local-event rate, we introduce the inverse fitted box rate,
\begin{equation}
 \Gamma_{\rm cross}=\vol\widehat\gamma_{\rm cl,cross},
 \qquad \tau_{\rm d}=\Gamma_{\rm cross}^{-1}.
 \label{eq:crossing-decay-time}
\end{equation}
Within an exponential regime, increasing time by $\tau_{\rm d}$ reduces the survival probability to $1/e$ of its previous value. With the selected intervals, $\tau_{\rm d}$ decreases from approximately $80.9$ at $T=0.740$ to $4.73$ at $T=0.760$. This reduction of about $94\%$ is much larger than the $26\%$ reduction in the median conversion delay. Temperature therefore affects the occurrence of selected growing clusters more strongly than the typical duration of their subsequent conversion.
After nucleation, bubble expansion is driven by the free-energy density difference between the phases and opposed by damping~\cite{Khlebnikov:1992,Ignatius:1994,Moore:1995wall,Haas:1998thermal}. In our temperature scan, the measured wall speed varies only weakly, helping to explain why the conversion delay changes much less than the characteristic time for cluster formation.

The ratio $\mathcal R(T)=\operatorname{median}(\Delta\tau^{\rm conv})/\tau_{\rm d}$ changes from about $0.35$ to $4.34$ between these temperatures. At the lower temperature, the characteristic time for a selected local event exceeds the conversion delay. At the higher temperature, conversion after crossing takes longer than this characteristic time. Similar fitted local and global rates can therefore accompany very different relative durations of the waiting and conversion stages. Section~\ref{sec:results-event-sequence} connects these durations to the measured cluster volumes and field evolution.

\subsection{Damping dependence of local decay and conversion}
\label{sec:results-damping}
\label{sec:results-scans}

At fixed temperature, changing $\eta$ changes the exchange of energy with the bath and the subsequent field dynamics, while the equilibrium Gibbs weight remains the same. This scan therefore probes the dynamical dependence of the transition. Initial kinetic relaxation is slower at weaker damping: the criterion used above gives $t_{\rm kin}=41.5$, $8.5$, and $4.5$ for $\eta=0.1$, $0.5$, and $1.0$, respectively. Since the noise amplitude also decreases with $\eta$ at fixed $T$, weaker damping slows the initial thermalization of the field. The survival curve can therefore start to decrease later at weaker damping, even when its subsequent exponential decay rate is comparable to that at larger damping.

\begin{figure}[htp]
\centering
\includegraphics[width=0.47\linewidth]{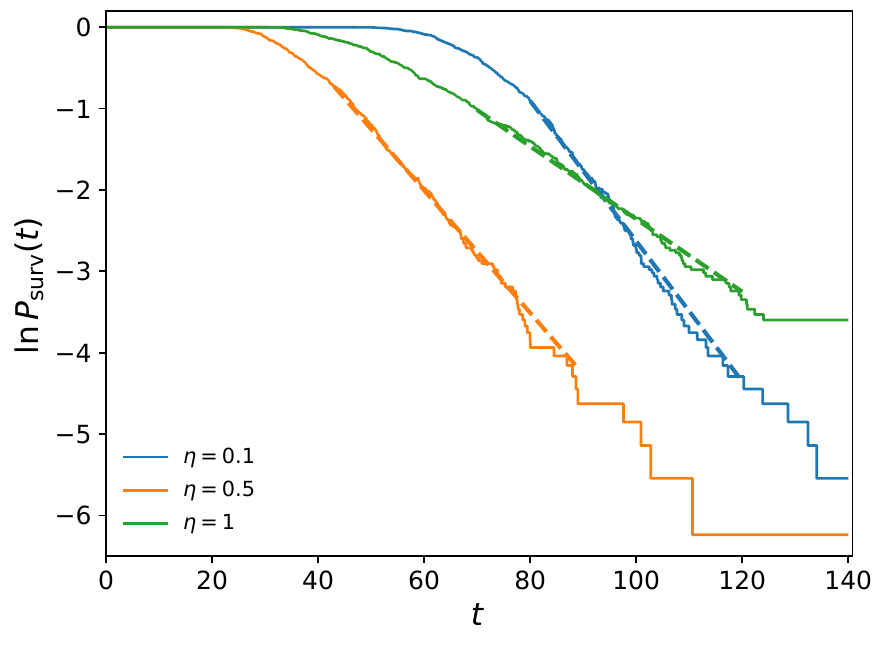}
\includegraphics[width=0.47\linewidth]{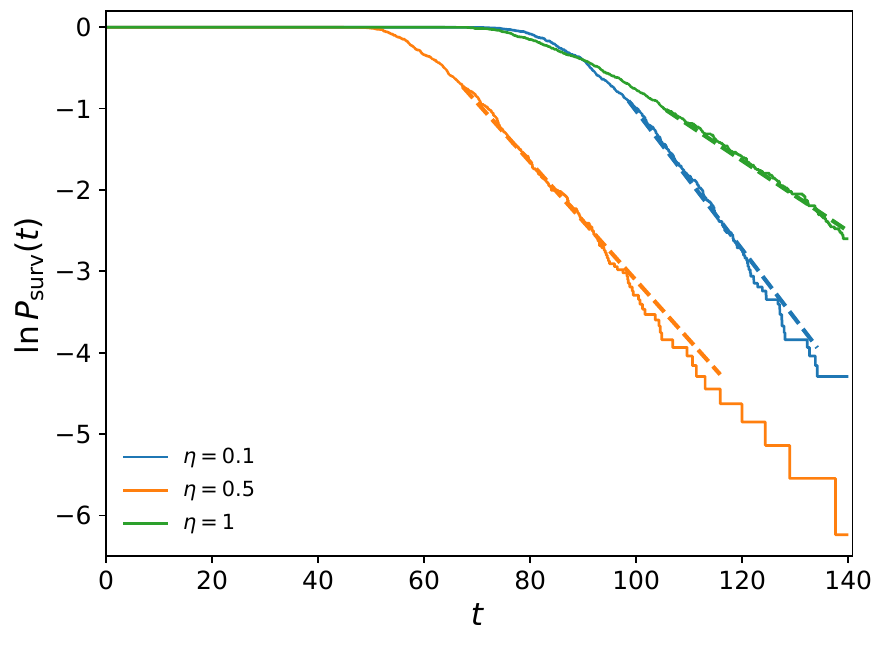}
\caption{Cluster-crossing (left) and global-conversion (right) log-survival probabilities at $T=0.750$. Each curve is shown to the final observation time $t=140$. Dashed segments show the exponential fits over the selected intervals.}
\label{fig:results-damping-survival}
\end{figure}

\begin{figure}[htp]
\centering
\includegraphics[width=0.66\linewidth]{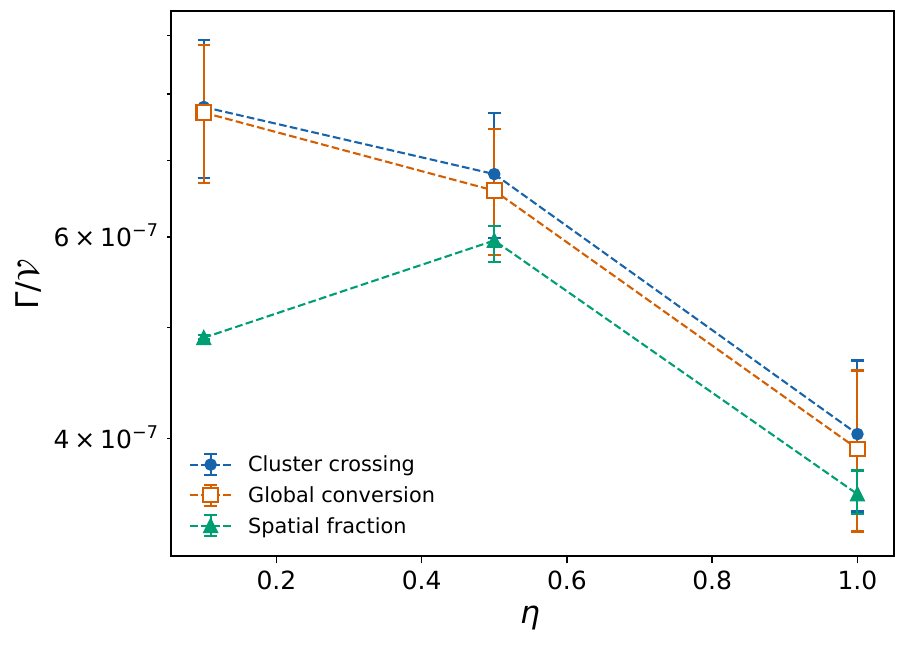}
\caption{Damping dependence of the volume-normalized rates from cluster crossing, global conversion and the spatial fraction at $T=0.750$. Crossing and global bars are $95\%$ likelihood intervals. Fraction bars show the sensitivity to the measured growth-speed range.}
\label{fig:results-damping-rates}
\end{figure}

Figure~\ref{fig:results-damping-survival} shows the cluster-crossing and global survival probabilities over the full recorded duration. The first recorded cluster crossings occur at $t_{\rm first}=49.80$, $20.00$, and $32.60$ for $\eta=0.1$, $0.5$, and $1.0$, respectively. The ordering of the first crossing times differs from that of the kinetic relaxation times. The formation of a growing cluster also requires a sufficiently large, spatially correlated field fluctuation.
To compare the subsequent decay, we extract rates from the selected intervals and compare them with the spatial-fraction estimates in Figure~\ref{fig:results-damping-rates} and Table~\ref{tab:damping-three-rates}.

\begin{table}[htbp]
\centering\small
\begin{tabular}{@{}cccc@{}}\toprule
$\eta$ & Crossing & Global conversion & Spatial fraction \\
\midrule
0.1 & $7.792\ [6.761,8.922]$ & $7.705\ [6.686,8.822]$ & $4.900\ [4.883,4.924]$ \\
0.5 & $6.809\ [5.988,7.701]$ & $6.586\ [5.791,7.451]$ & $5.958\ [5.704,6.136]$ \\
1.0 & $4.038\ [3.456,4.681]$ & $3.920\ [3.320,4.588]$ & $3.579\ [3.439,3.753]$ \\
\bottomrule\end{tabular}
\caption{Langevin rates at fixed temperature $T=0.750$. Entries give $10^7\Gamma/\vol$. Brackets in the first two rate columns give $95\%$ likelihood intervals. In the last column they give the range obtained by refitting at the smallest and largest retained trajectory-mean speeds.}
\label{tab:damping-three-rates}
\end{table}

The crossing and global rates show the same damping dependence: their values at $\eta=0.1$ and $0.5$ are close relative to their statistical uncertainties, whereas both decrease at $\eta=1.0$. The spatial-fraction estimate also decreases between $\eta=0.5$ and $1.0$, but has a different ordering at smaller damping, with a lower value at $\eta=0.1$ than at $0.5$.

The fraction estimate connects the appearance of bubbles to their subsequent growth, since the converted volume depends on both how often bubbles form and how rapidly they expand. For a given fraction history, a model with faster growth requires a smaller nucleation rate to account for the same converted volume~\cite{Ramos:1999,BergDubey:2008}. Understanding the difference at $\eta=0.1$ therefore requires examining the growth dynamics used in the fraction fit alongside the event-time statistics.

\begin{figure}[htp]
\centering
\includegraphics[width=0.66\linewidth]{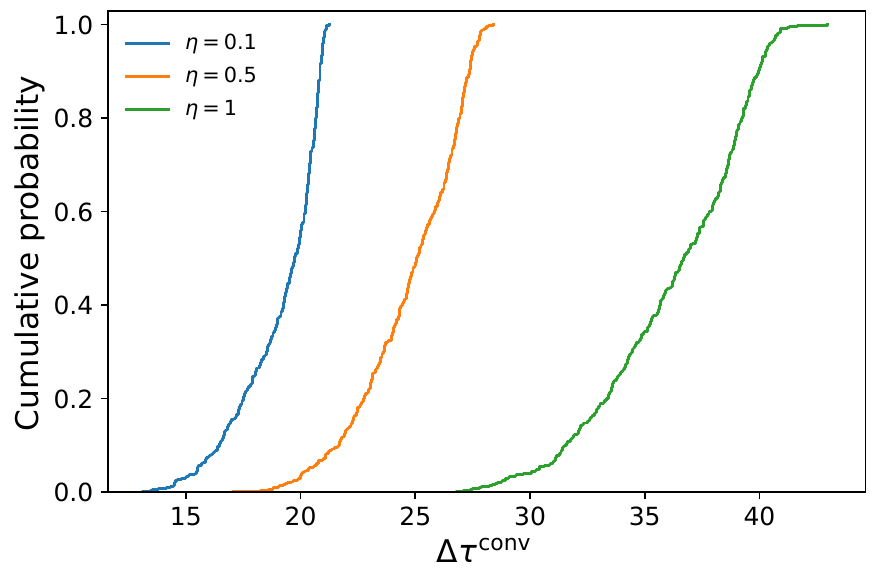}
\caption{Cumulative distributions of the crossing-to-global conversion delay at $T=0.750$.
The medians are $19.75$, $25.05$, and $36.70$ for $\eta=0.1$, $0.5$, and $1.0$, respectively, from $505$, $511$, and $474$ trajectories with both events recorded. Each distribution is normalized by its recorded pair count.}
\label{fig:results-damping-delay}
\end{figure}

Figure~\ref{fig:results-damping-delay} provides a direct measure of the elapsed time between cluster crossing and global conversion. The delay distributions shift to longer times as damping increases. In particular, conversion is faster at $\eta=0.1$ than at $\eta=0.5$, even though their fitted crossing rates are similar. Thus, the weak damping dependence of the crossing rate over this range accompanies a clearer change in the duration of subsequent conversion.

After crossing, the growing true-vacuum regions must expand further before the volume-averaged field reaches the global threshold. Their expansion is driven by the free-energy difference between the phases and opposed by damping and interface curvature~\cite{Ignatius:1994,Haas:1998thermal,Megevand:2023}. The longer conversion delays at larger $\eta$ are consistent with slower bubble expansion.
A decrease in wall velocity with increasing damping was also found in spherically symmetric $(3+1)$-dimensional Langevin simulations of a scalar field~\cite{Haas:1998thermal}.
Section~\ref{sec:results-event-sequence} examines the cluster growth and wall motion in our simulations, including how the measured growth dynamics enter the spatial-fraction estimate.

The crossing rate probes a different stage: the formation of configurations that satisfy the crossing and subsequent confirmation criteria. For decay from an approximately stationary metastable ensemble, Langer's theory separates the equilibrium statistical weight from the dynamics near the critical configuration. For the Langevin dynamics considered here, this gives~\cite{Langer:1969bc,Berera:2019,GouldHirvonen2021,Gould:2026dynamics}

\begin{equation}
 \gamma_{\rm L}(\eta,T)
 =\frac{\kappa_\eta}{\omega_-}\,\gamma_{\rm TST}(T),
 \qquad \omega_-=\sqrt{|\lambda_-|}.
 \label{eq:results-langer-factorization}
\end{equation}

Here $\gamma_{\rm TST}$ is the equilibrium transition-state flux per unit volume. At fixed temperature, potential and lattice parameters, both $\gamma_{\rm TST}$ and $\omega_-$ are independent of $\eta$. Their contributions therefore cancel in the ratio,
\begin{equation}
 \frac{\gamma_{\rm L}(\eta,T)}{\gamma_{\rm L}(0.5,T)}
 =\frac{\kappa_\eta}{\kappa_{0.5}}.
 \label{eq:results-langer-ratio}
\end{equation}

We compare the measured crossing-rate ratios with this prediction using the negative mode of the reference saddle defined in Section~\ref{sec:excursion-components}. For the bare potential employed in our simulations, we obtain
\begin{equation}
 \frac{\kappa_{0.1}}{\kappa_{0.5}}\simeq1.89,
 \qquad
 \frac{\kappa_{1.0}}{\kappa_{0.5}}\simeq0.58.
 \label{eq:results-kappa-ratios}
\end{equation}

The corresponding cluster-crossing rate ratios are $1.14$ and $0.59$. Using the matched continuum potential of Section~\ref{sec:matching} at $\mu_3=0.0125$ gives the corresponding growth-rate ratios of $1.55$ and $0.65$, respectively. Both calculations are consistent with the observed reduction in the rate between $\eta=0.5$ and $1.0$, while predicting a larger enhancement at $\eta=0.1$ than observed. The fitted rate ratios remain unchanged when we choose comparable minimum verification times across the damping scan (Appendix~\ref{app:results-checks}).

The negative-mode factor describes motion close to the saddle. A larger $\kappa_\eta$ means faster growth of a small displacement along its unstable direction, but does not describe the full nonlinear evolution of configurations that leave this region. Some of these configurations can return to the metastable phase instead of completing the transition. Such returns can reduce the decay rate beyond the near-saddle prediction, particularly when dissipation is weak~\cite{Grabert:1988,Hanggi:1990,Gould:2026dynamics}. They provide a possible explanation for why the increase in $\kappa_\eta$ at smaller damping is not accompanied by a comparable increase in the measured crossing rate. This interpretation is also compatible with the shorter conversion delays of the selected histories: rapid growth after a successful crossing need not imply a proportionally larger frequency of such decay events.

\subsection{Spatial growth between crossing and global conversion}
\label{sec:results-event-sequence}

\begin{figure}[htp]
\centering
\includegraphics[width=.7\linewidth]{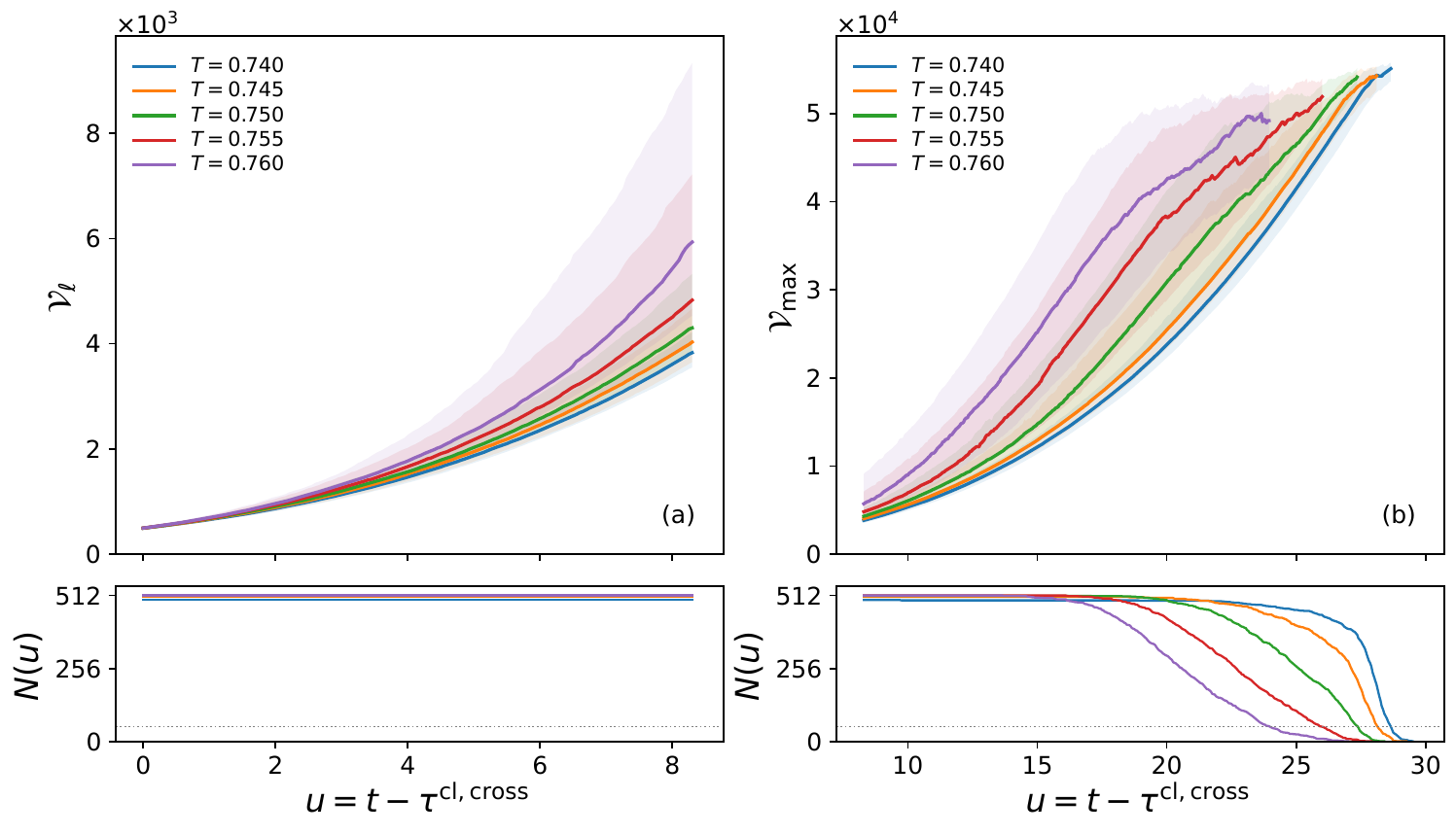}
\caption{Occupied volumes aligned at crossing for the temperature scan at $\eta=0.5$. The selected lineage is followed until confirmation (left), and the largest component afterwards (right). Lines are medians; bands span the 16th--84th percentiles of contributing trajectories. The lower panels give their numbers. Curves are shown while at least 52 trajectories contribute. Both columns measure time from crossing.}
\label{fig:results-temperature-growth}
\end{figure}

Figure~\ref{fig:results-temperature-growth} shows the occupied volumes of the selected lineages up to confirmation and of the largest clusters thereafter, with time measured from crossing. The median volumes at crossing are close because the same size criterion is applied at every temperature. They separate during the verification interval, while almost all the selected trajectories still contribute. At higher temperature, the selected cluster typically occupies more volume at the same elapsed time. Thus part of the temperature dependence seen in the global event times persists even when the time spent waiting for the first crossing is removed.

\begin{figure}[htp]
\centering
\includegraphics[width=.7\linewidth]{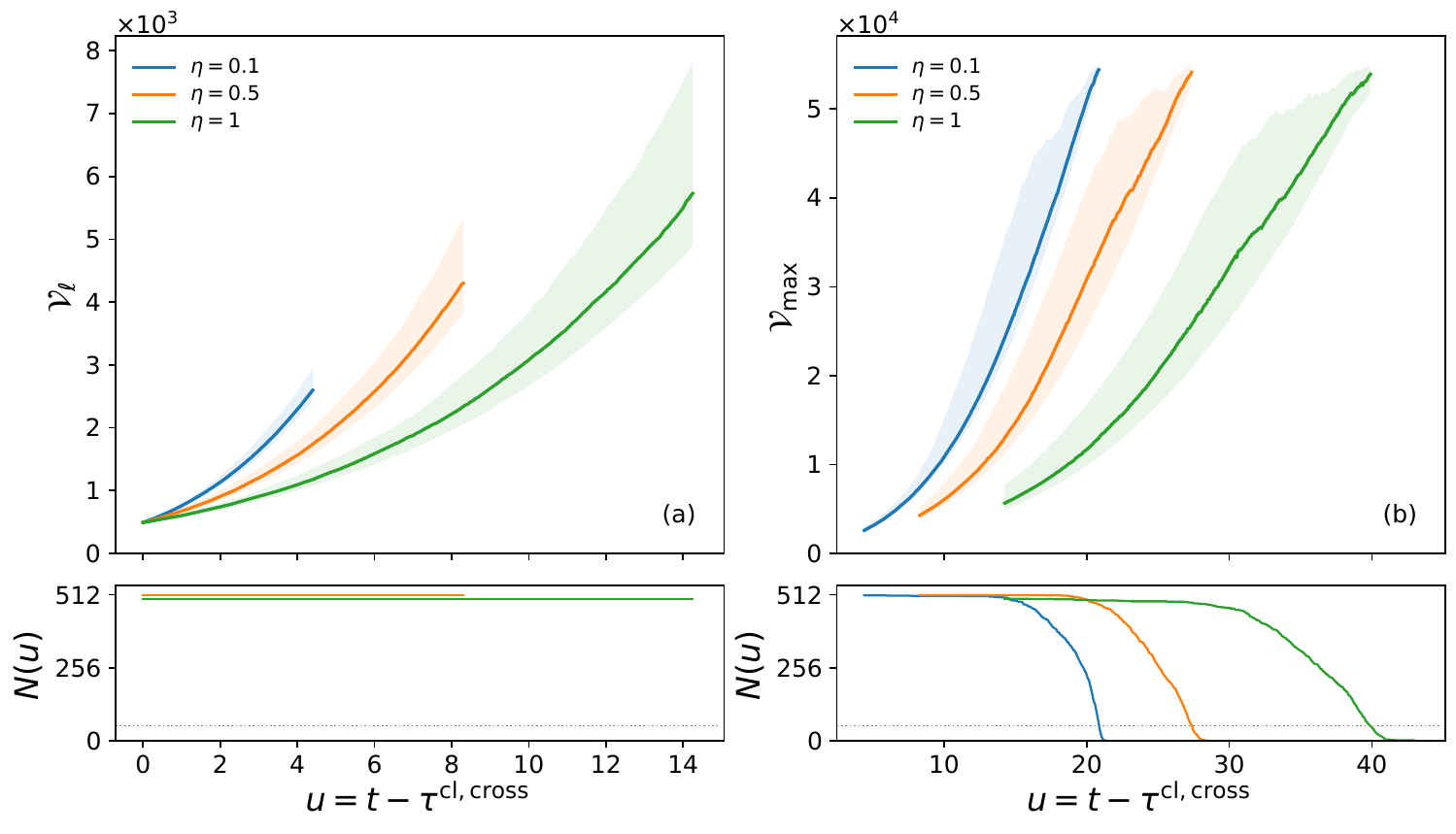}
\caption{Crossing-aligned occupied volumes at $T=0.750$ for three damping coefficients. Lineage records end at confirmation, after $4.40$, $8.30$ and $14.25$ time units for increasing $\eta$, as set by the verification rule. Bands and contributor counts have the same meaning as in Figure~\ref{fig:results-temperature-growth}. Post-confirmation records end at global conversion, so later times contain only trajectories whose conversion takes longer.}
\label{fig:results-damping-growth}
\end{figure}

Figure~\ref{fig:results-damping-growth} resolves a similar ordering with damping. Over the time shared by all three lineage records, the median volume grows fastest at $\eta=0.1$. The different endpoints of these records are fixed by the damping-dependent confirmation time. After confirmation we measure the largest component, which may acquire volume by merging with other regions. The declining counts in the lower panels show where early converters have already left the sample. We therefore use the early common times to compare growth and measure the interface velocity separately below.

\begin{figure}[htp]
\centering
\includegraphics[width=.80\linewidth]{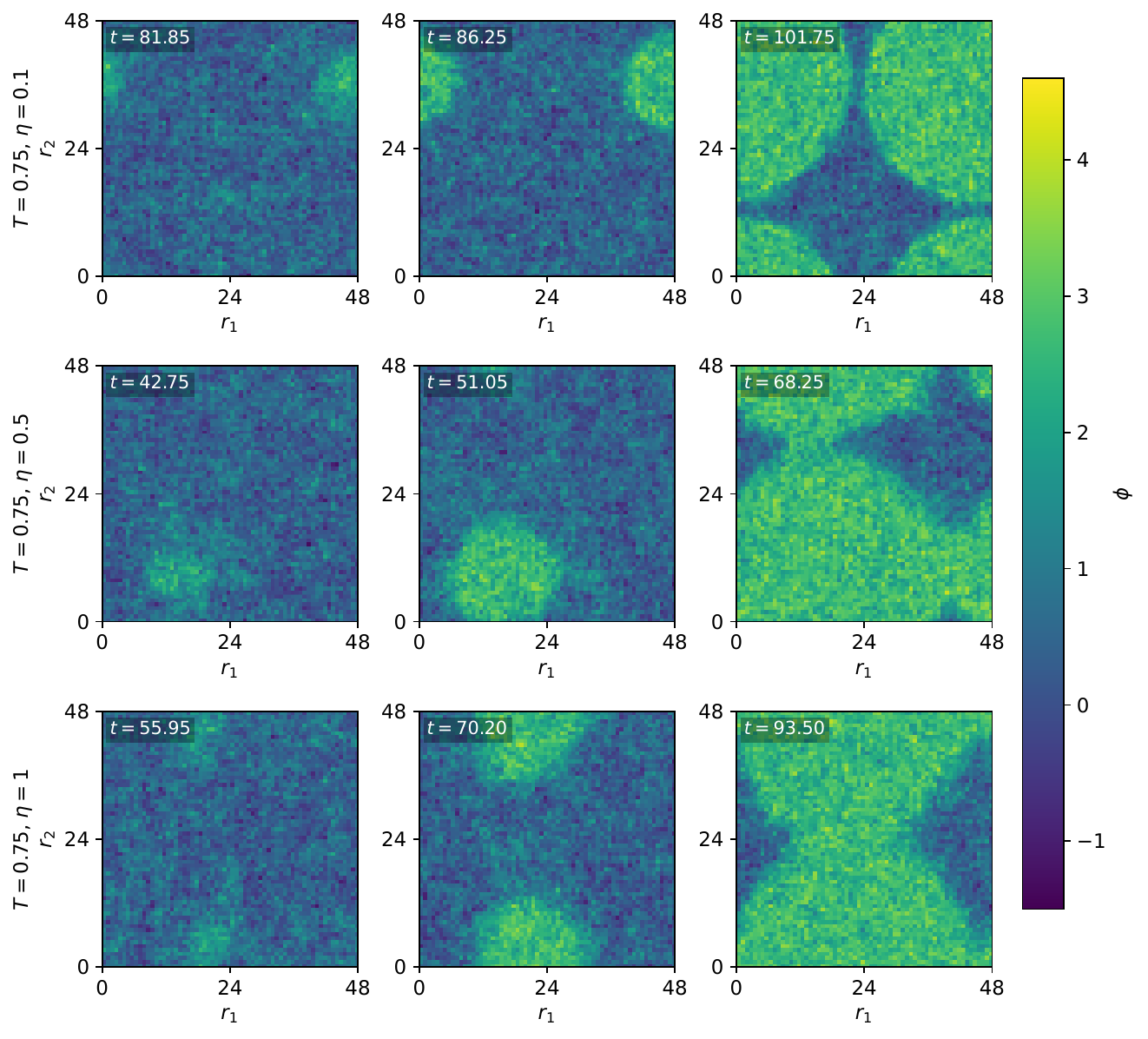}
\caption{Field slices for the damping scan at $T=0.750$. Rows show $\eta=0.1$, $0.5$ and $1.0$, using samples 272, 497 and 128. Columns show crossing, confirmation and global conversion; the corresponding conversion delays are $19.90$, $25.50$ and $37.55$. All panels use the same colour scale.}
\label{fig:langevin-damping-slices}
\end{figure}

Figure~\ref{fig:langevin-damping-slices} follows one decay at each damping, chosen from the saved examples by proximity to the median conversion delay. At crossing the positive-field region occupies a small part of the slice. By global conversion it extends across much of the plane, while regions of the original phase are still visible. The global threshold thus marks a change in the spatial mean during conversion. We measure the wall motion using the full three-dimensional field configurations.

For a smooth moving interface the volume swept out per unit time is $\int_\Sigma v_{\rm n}\,\dd A$. Occupied volume thus depends on both interface area and normal speed. To measure the speed, we smooth $\phi$ and $\pi$ with the same periodic Gaussian of width $\Delta x$, obtaining $\phi_\sigma$ and $\pi_\sigma$, and locate the interface at $\phi_\sigma=\phi_{\rm th}$. At a point on this interface, the local field changes at rate $\pi_\sigma$, while $|\nabla\phi_\sigma|$ gives its change per unit distance through the wall. The outward normal of the above-threshold region points toward decreasing $\phi_\sigma$, giving a positive speed for expansion~\cite{Osher:1988}. We then average over the interface $\Sigma$ of the largest component:
\begin{equation}
 v_{\rm n}=\frac{\pi_\sigma}{|\nabla\phi_\sigma|},\qquad
 \overline v_{\rm n}(t)=\frac{1}{A(t)}\int_{\Sigma(t)}v_{\rm n}\,\dd A,
 \qquad A(t)=\int_{\Sigma(t)}\dd A.
 \label{eq:wall-normal-speed}
\end{equation}
We select compact, dominant components with $8\le R^{\rm(eq)}\le16$. For each retained trajectory we average over its qualifying frames, and then average the trajectory means with equal weights. Appendix~\ref{app:fraction-growth} specifies the geometric cuts and the numbers of contributing trajectories.

\begin{figure}[htbp]
\centering
\includegraphics[width= \linewidth]{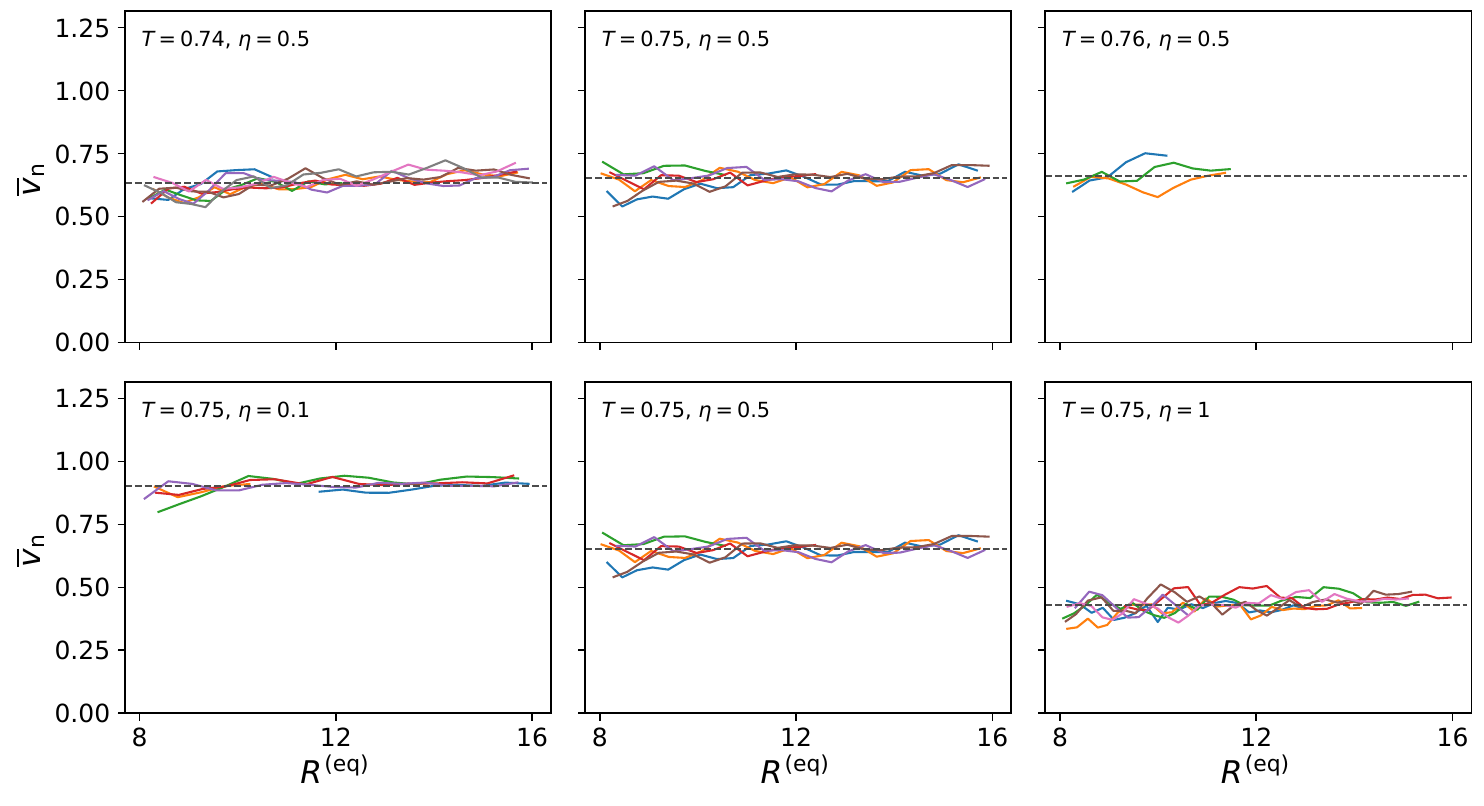}
\caption{Area-averaged normal interface speeds in Langevin evolution. The upper row compares three temperatures at $\eta=0.5$; the lower row compares three damping coefficients at $T=0.750$. Each coloured line follows one saved trajectory through the retained frames, in time order. Dashed horizontal lines give the equal-weight averages of the trajectory means. The central panels repeat the common parameter point.}
\label{fig:langevin-wall-speed}
\end{figure}

At $\eta=0.5$, the mean interface speed varies only from $0.63$ to $0.67$ across the five temperatures (Figure~\ref{fig:langevin-wall-speed} and Table~\ref{tab:fraction-speeds-rates}). The faster growth of the occupied volume at higher temperatures therefore cannot be explained by changes in the measured wall speed alone. Occupied volume can also change through differences in surface area and connectivity. At fixed $T=0.750$, the speed drops from $0.90$ to $0.43$ between $\eta=0.1$ and $1.0$. Here slower interface motion gives a direct contribution to the longer crossing-to-global delay at stronger damping.

These speeds also connect spatial growth to the fraction rates shown in Figures~\ref{fig:results-temperature-rates} and~\ref{fig:results-damping-rates}. We insert the measured speed into the nucleation-and-growth model and fit the ensemble-averaged $f_{\FV}(t)$ through the intermediate stage of conversion. The calculation accounts for growth in the finite periodic box; its equations and fit curves are given in Appendix~\ref{app:fraction-growth}. The fitted $\gamma_{\rm frac}$ describes the formation rate needed by this average growth model to reproduce the spatial conversion. Its fitting interval is defined in the common simulation time, whereas $\Delta\tau_i^{\rm conv}$ is measured separately for each trajectory.

For the temperature scan, $\gamma_{\rm frac}$ reproduces the strong increase seen in the first-event rates and lies above them at the highest temperature. The damping scan gives a clearer distinction: at $\eta=0.1$ the fraction rate is below that at $\eta=0.5$, even though walls move faster and the fitted crossing rate is slightly larger. The crossing observable counts the first selected growing cluster in each trajectory; the fraction weights the volume converted throughout the ensemble and is interpreted using an average speed and a constant formation rate. Comparing them tests how well that simple growth description connects local events to the conversion of the whole volume.

\section{Metastable-state preparation and Hamiltonian decay}
\label{sec:results-hamiltonian}

We next consider Hamiltonian evolution from metastable ensembles prepared by HMC. The lattice, potential and event definitions are the same as above, while the bath is absent during the physical evolution. This comparison examines how the cluster-crossing rate and subsequent conversion depend on the preparation of the metastable state and the real-time dynamics.

\subsection{Preparation and characterization of the metastable ensembles}
\label{sec:results-metastable-ensembles}

The Hamiltonian simulations require an initial ensemble that contains thermal fluctuations within the metastable phase before real-time evolution begins. We prepare the fields using the soft sampling and subsequent hard restriction defined in Section~\ref{sec:metastable-ensembles}, at $T=0.740$, $0.750$ and $0.760$. The lattice and bare potential are unchanged.

To specify the collective variable introduced in Section~\ref{sec:metastable-ensembles}, we smooth the field with a normalized periodic Gaussian kernel of standard deviation $3\Delta x$, truncated at nine lattice spacings in each Cartesian direction. This reduces the influence of short-wavelength fluctuations on the classification. The collective variable $S[\phi]$ is the maximum displacement of the smoothed field from $\phi_{\FV}$ towards the true vacuum. The stopping regions are $A=\{S\le0.8\}$ and $B=\{S\ge2.2\}$.

We run four independent source HMC chains from different initial fields at each temperature to compare the statistics obtained from different starting points. Each proposed field $\phi'$ that passes the Metropolis test undergoes the following auxiliary test:
\begin{enumerate}
\item If $S[\phi']\le0.8$, the update is accepted immediately.
\item If $S[\phi']\ge2.2$, the update is rejected and the previous field is retained.
\item If $0.8<S[\phi']<2.2$, one auxiliary trajectory is evolved from $\phi'$ according to Eq.~\eqref{eq:aux-stochastic}. We use a stochastic Heun step $\delta s=0.01$ and check $S$ every ten steps until the trajectory first reaches either stopping region. An $A$ first hit accepts the original proposed field $\phi'$; a $B$ first hit retains the previous field.
\end{enumerate}
The next HMC proposal starts from the field retained by this update. For a given candidate, the probability of passing the auxiliary test is $q_A^{\rm aux}[\phi']$, defined in Eq.~\eqref{eq:aux-return}. One auxiliary trajectory with independent noise therefore implements this acceptance probability directly. The resulting source chain has the soft distribution in Eq.~\eqref{eq:soft-ensemble} as its stationary distribution.

After discarding the first 1000 proposals of each source chain, we select candidate records across the remaining histories. The candidate counts and proposal ranges are listed in Table~\ref{tab:hmc-initial-ensembles}. This reduces the cost of the repeated auxiliary tests used to construct the hard ensemble. For a field in $A$ or $B$, the return probability is already fixed at one or zero. For a field between these regions, we evolve $N_{\rm aux}$ independent auxiliary trajectories, each starting from the same candidate field. Once all trajectories have reached a stopping region, we estimate the return probability as $\widehat q_A=n_A/N_{\rm aux}$, where $n_A$ counts first arrivals in $A$. We initially use 64 trials and add 192 trials for candidates selected for further classification. The corresponding confidence interval is denoted by $[q_-,q_+]$.

Candidates with $\widehat q_A>1/2$ are then retained with probability $1/(2\widehat q_A)$, with the finite candidate-selection correction specified in Appendix~\ref{app:hmc-hard-export}. This second step removes the additional return-probability weight in the soft ensemble. Writing $q_A=q_A^{\rm aux}[\phi]$, the reweighting from the soft ensemble to the approximately hard-restricted ensemble can be summarized schematically as
\begin{equation}
 \rho_{\rm hard}^{\rm app}[\phi] \propto \underbrace{\ee^{-\mathcal U_{\lat}[\phi]/T}q_A }_{\text{soft weight}}
 \,
 \underbrace{\frac{\bm 1[\widehat q_A>1/2]}{2\widehat q_A} }_{p_{\rm keep}}
 \;\approx\;
 \frac12\underbrace{\ee^{-\mathcal U_{\lat}[\phi]/T}\bm 1[q_A>1/2]}_{\text{hard weight}}.
 \label{eq:hmc-approx-hard-density}
\end{equation}
Here $p_{\rm keep}=0$ when $\widehat q_A\le1/2$. The approximation arises from replacing the true return probability $q_A$ by its finite-trial estimate $\widehat q_A$.

Finite trial counts introduce uncertainty in the hard classification. We report the number of retained fields whose interval contains $1/2$, namely $q_-\le1/2\le q_+$ despite $\widehat q_A>1/2$. These are the uncertain classifications in Table~\ref{tab:hmc-initial-ensembles}. All auxiliary trajectories used for the final samples have reached a stopping region. Details of the smoothing kernel, source-chain initialization, detailed balance and finite-trial intervals are collected in Appendix~\ref{app:hmc-hard-export}.

\begin{table}[t]
\centering
\begin{tabular}{ccrrr}
\toprule
$T$ & Source proposal range & Candidates & Retained fields & Uncertain classifications \\
\midrule
0.740 & $(1000,48000]$  & 1024 & 518 & $12\;(2.32\%)$ \\
0.750 & $(1000,144000]$ & 2048 & 550 & $45\;(8.18\%)$ \\
0.760 & $(1000,144000]$ & 5720 & 544 & $79\;(14.52\%)$ \\
\bottomrule
\end{tabular}
\caption{Preparation of the approximately hard-restricted ensembles. Proposal indices refer separately to each of the four source chains; candidate and retained-field counts are totals over the four chains. Candidates are field records selected from the soft source histories. The last column counts retained fields whose recorded return-probability confidence interval contains $1/2$.}
\label{tab:hmc-initial-ensembles}
\end{table}

\begin{figure}[t]
\centering
\includegraphics[width=.8\textwidth]{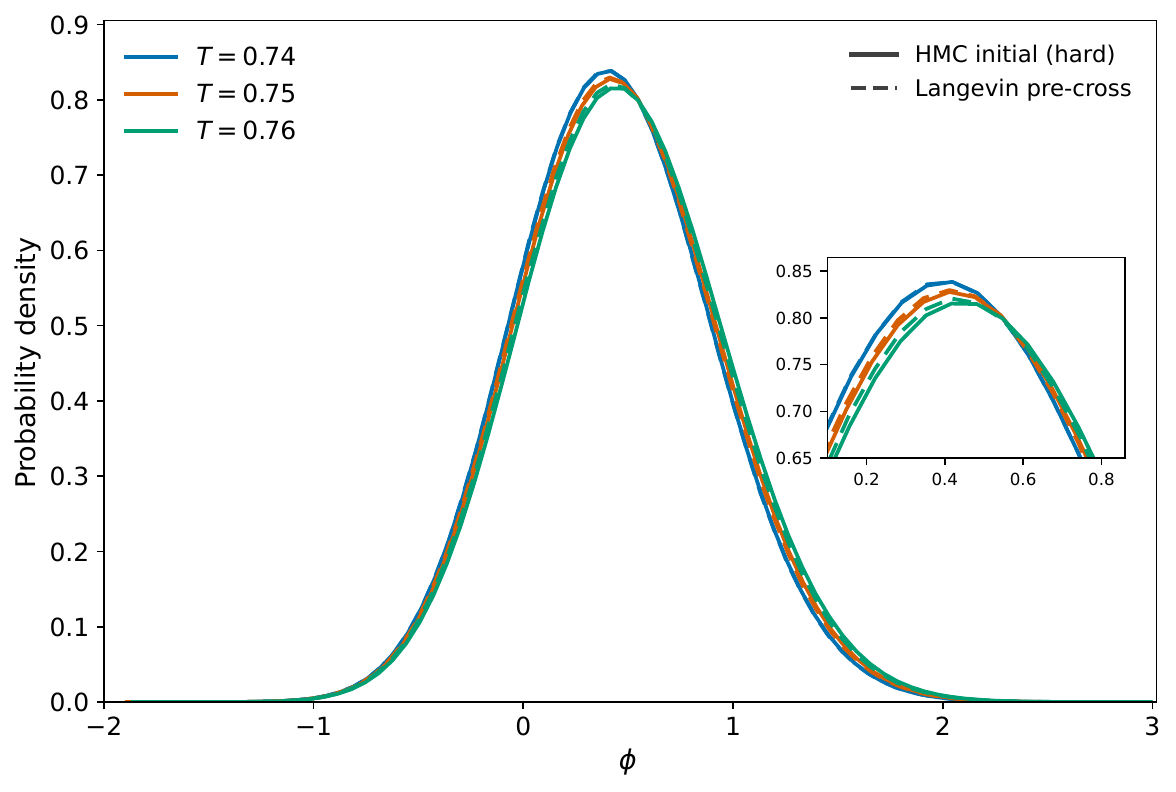}
\caption{Normalized lattice-site field distributions for the HMC initial ensembles (solid) and Langevin evolution at $\eta=0.5$ (dashed). Colours indicate temperature. The Langevin times are $22.5$, $19.5$ and $18.0$ at increasing temperature. The HMC curves give equal weight to each retained field in Table~\ref{tab:hmc-initial-ensembles}. The inset resolves the differences near the peaks.}
\label{fig:hmc-initial-phi}
\end{figure}

Figure~\ref{fig:hmc-initial-phi} compares the lattice-site field distributions of the prepared HMC ensembles with those reached during Langevin evolution at $\eta=0.5$. The Langevin curves use all 512 trajectories at $t=22.5$, $19.5$ and $18.0$ for $T=0.740$, $0.750$ and $0.760$, respectively. These are the last regularly saved times before the first recorded crossing at each temperature.

The distributions from the two preparations overlap closely. Increasing temperature broadens them and shifts their peaks towards larger fields, reflecting fluctuations in the asymmetric potential. The HMC distribution lies slightly further towards the true-vacuum side, most visibly at $T=0.760$. This comparison shows that the preparations produce similar local fluctuation distributions before decay.

We examine sampling across the four source chains using both local fluctuations and fixed-distance correlations. Appendix~\ref{app:hmc-diagnostics} shows the variance and $C_4$, the field correlation over four lattice spacings, as functions of the HMC proposal number. These quantities probe local fluctuation amplitudes and spatial structure, respectively. The low-temperature histories agree well across chains. At the highest temperature, several chains exhibit longer periods of repeated configurations, and the estimated observables depend more strongly on the choice of sampling interval.

\subsection{Local decay and global conversion without an external bath}
\label{sec:results-hamiltonian-comparison}

We now evolve the prepared ensembles with Hamiltonian dynamics at $T=0.74$, $0.75$ and $0.76$, using $518$, $550$ and $544$ trajectories, respectively. Here $T$ specifies the initial ensemble. During subsequent evolution, each trajectory conserves its energy, and the field modes exchange energy through their nonlinear interactions. The largest recorded relative energy error is below $3.6\times10^{-8}$ across the three ensembles.

\begin{figure}[H]
\centering
\includegraphics[width=.47\textwidth]{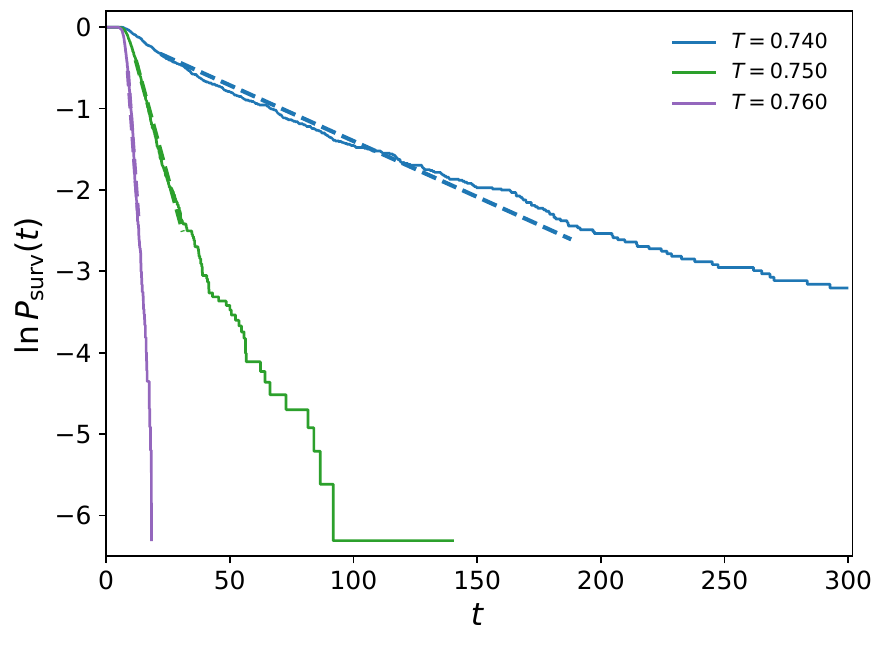}
\includegraphics[width=.47\textwidth]{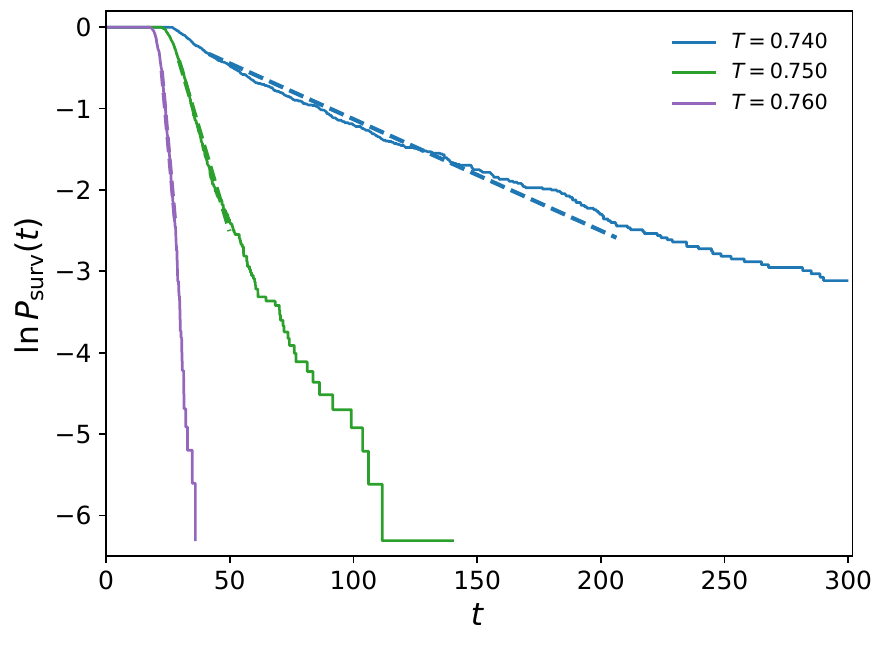}
\caption{Hamiltonian cluster-crossing (left) and global-conversion (right) log-survival probabilities at the three initial temperatures. Solid curves show the measurements. Dashed segments show the exponential fits over the selected intervals.}
\label{fig:hamiltonian-survival}
\end{figure}

Figure~\ref{fig:hamiltonian-survival} shows the cluster-crossing and global-conversion survival probabilities. Time is measured from the start of Hamiltonian evolution. Both curves move to earlier times and become steeper as the initial temperature increases. We extract rates from the dashed fit segments using the procedure of Section~\ref{sec:three-observables}. The global intervals cover approximately the same survival-probability ranges as the corresponding crossing intervals. Table~\ref{tab:hamiltonian-rates} also includes the rate inferred from the spatial fraction.

\begin{table}[htbp]
\centering\small
\begin{tabular}{@{}cccc@{}}\toprule
$T$ & Crossing & Global conversion & Spatial fraction \\
\midrule
0.740 & $1.241\ [1.116,1.378]$ & $1.239\ [1.116,1.378]$ & $1.161\ [1.161,1.161]$ \\
0.750 & $10.034\ [9.045,11.200]$ & $9.276\ [8.360,10.339]$ & $7.788\ [7.577,7.914]$ \\
0.760 & $38.435\ [34.650,42.569]$ & $30.971\ [27.967,34.346]$ & $28.944\ [23.624,34.012]$ \\
\bottomrule\end{tabular}
\caption{Hamiltonian rates at the three initial temperatures. Entries give $10^7\Gamma/\vol$. Brackets in the first two rate columns give $95\%$ source-chain bootstrap intervals. In the last column they give the range obtained by refitting at the smallest and largest retained trajectory-mean speeds.}
\label{tab:hamiltonian-rates}
\end{table}

\begin{figure}[htbp]
\centering
\includegraphics[width=.7\textwidth]{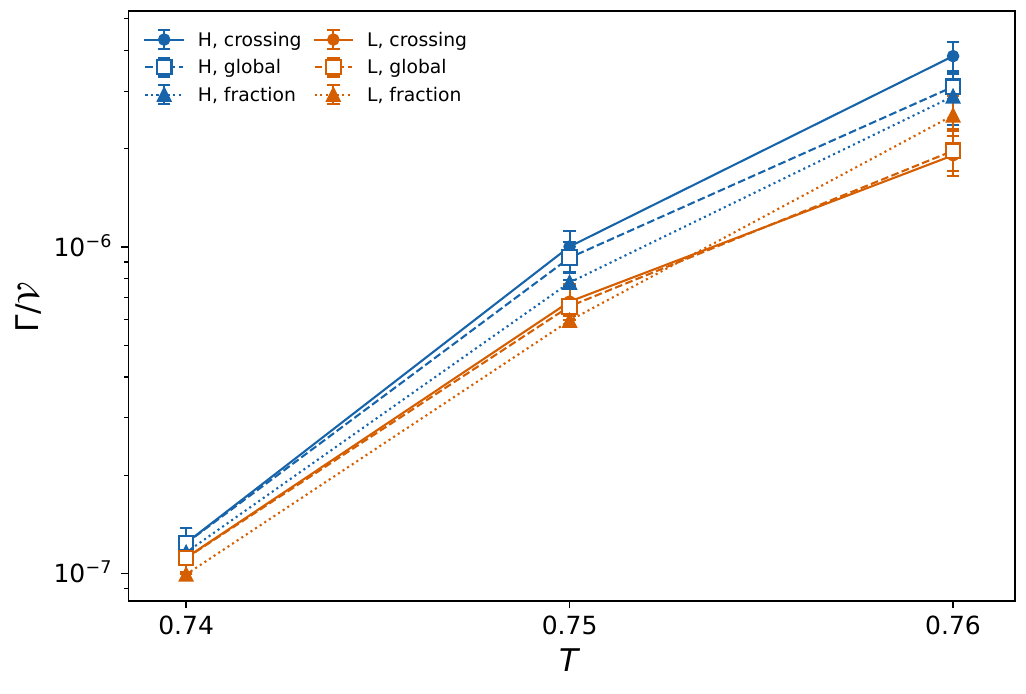}
\caption{Volume-normalized rates for Hamiltonian evolution (blue) and Langevin evolution at $\eta=0.5$ (orange). Circles, open squares and triangles denote crossing, global conversion and $\gamma_{\rm frac}$, respectively. All points use their actual temperatures; lines guide the eye. Crossing and global bars show $95\%$ statistical intervals, using source-chain bootstrap resampling for Hamiltonian evolution and likelihood intervals for Langevin evolution. Fraction bars show sensitivity to the measured speed range, rather than a statistical confidence interval.}
\label{fig:hamiltonian-langevin-rates}
\end{figure}

Figure~\ref{fig:hamiltonian-langevin-rates} compares the Hamiltonian rates with the Langevin results at $\eta=0.5$. In both simulations the cluster-crossing rate increases by more than an order of magnitude over the temperature scan. The two rates are closest at $T=0.740$, where their statistical intervals overlap. The Hamiltonian crossing rate rises more steeply with temperature, reaching about twice the Langevin rate at $T=0.760$. At this temperature, the difference between the two dynamics is smaller for global conversion and the spatial fraction. For both dynamics the fraction fits use the same periodic-volume growth model with the wall speeds measured in Sections~\ref{sec:results-event-sequence} and~\ref{sec:results-hamiltonian-conversion}.

Figure~\ref{fig:hmc-initial-phi} shows that the HMC ensembles and the fields obtained from Langevin evolution have similar single-site field distributions before decay. Nucleation probes a rarer fluctuation in which the field is correlated over a region the size of a critical bubble~\cite{GouldHirvonen2021}. Both simulations use the same lattice Hamiltonian, which fixes the equilibrium weight of such configurations relative to the metastable phase at each temperature~\cite{Hirvonen:2026prl}. The temperature dependence of this weight offers a natural explanation for the steep rise of both crossing rates.

The dynamical factor gives the net flux towards the stable phase per unit statistical weight of near-critical configurations~\cite{Gould:2026dynamics}. In Langevin evolution these configurations can exchange energy with the bath. In Hamiltonian evolution, nonlinear interactions transfer energy between field modes, so a growing fluctuation draws on the energy already present in the field.

If the two systems sample the same metastable distribution during the rate measurements, the equilibrium statistical weight cancels in the ratio of nucleation rates. The trend in Figure~\ref{fig:hamiltonian-langevin-rates} would then suggest that the Hamiltonian dynamical factor increases relative to its Langevin counterpart as the temperature rises. The unstable mode of the fixed reference saddle used in Section~\ref{sec:results-damping} alone cannot account for this trend, since its growth-rate ratio $\kappa_0/\kappa_{0.5}$ is independent of temperature.
The Hamiltonian crossing and global-conversion rates also separate as the temperature rises. We next examine how the time between these events affects the shape of the global survival curve.

\subsection{From cluster crossing to global conversion}
\label{sec:results-hamiltonian-conversion}

\begin{figure}[htbp]
\centering
\includegraphics[width=\textwidth]{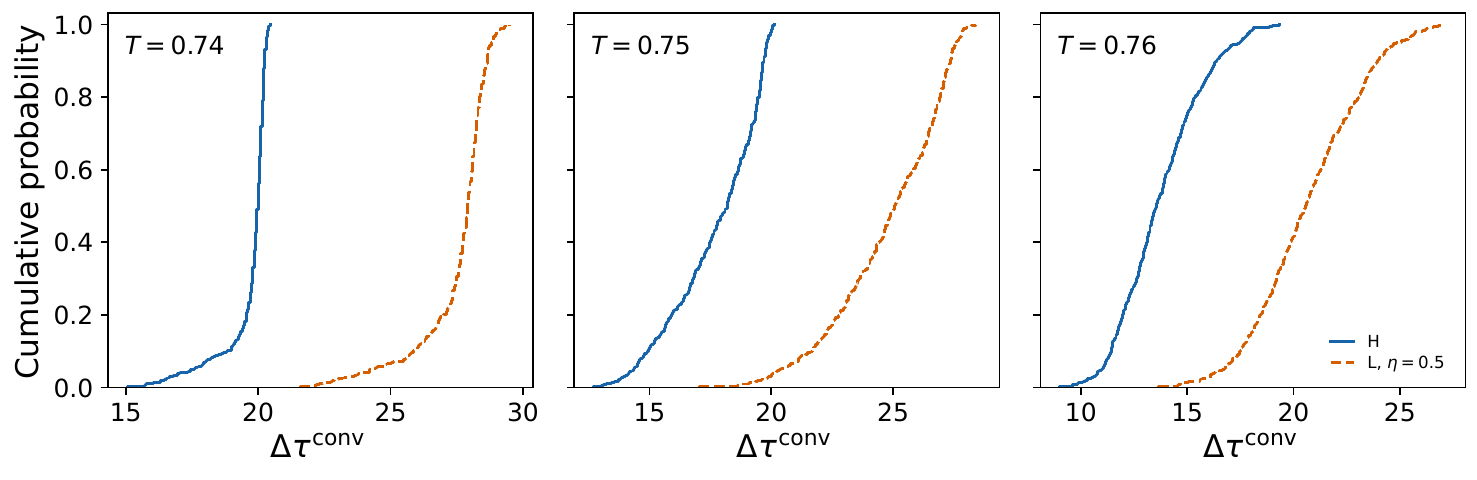}
\caption{Cumulative distributions of the conversion delay $\Delta\tau^{\rm conv}$ for Hamiltonian evolution (solid) and Langevin evolution at $\eta=0.5$ (dashed) at the three temperatures. Only trajectories with both events recorded are included.}
\label{fig:hamiltonian-conversion-cdf}
\end{figure}

For each trajectory with both events recorded, we measure $\Delta\tau^{\rm conv}=\tau^{\rm glob}-\tau^{\rm cl,cross}$. Figure~\ref{fig:hamiltonian-conversion-cdf} compares its cumulative distribution under Hamiltonian and Langevin evolution. The Hamiltonian median delays are $20.00$, $18.20$ and $13.55$ at $T=0.74$, $0.75$ and $0.76$, respectively. The corresponding Langevin medians at $\eta=0.5$ are $27.90$, $25.05$ and $20.55$. The Hamiltonian distributions are shifted towards shorter conversion times at all three temperatures.

At $T=0.740$, the conversion delays have a much smaller spread than the crossing times. The global survival curve is consequently close to a horizontal translation of the crossing curve. At $T=0.760$, the standard deviation of the conversion delay in Hamiltonian evolution reaches $1.94$, comparable to the standard deviation of the crossing time, $2.43$. The global survival curve also broadens (Figure~\ref{fig:hamiltonian-survival}).

The spread of global conversion times depends on both the fluctuations in the conversion delay and its correlation with the crossing time. Using Eq.~\eqref{eq:growth-delay}, we obtain
\begin{equation}
\begin{aligned}
 \operatorname{Var}(\tau^{\rm glob})  ={}&\operatorname{Var}(\tau^{\rm cl,cross}) +\operatorname{Var}(\Delta\tau^{\rm conv}) +2\operatorname{Cov} (\tau^{\rm cl,cross},\Delta\tau^{\rm conv}).
\end{aligned}
\label{eq:conversion-time-variance}
\end{equation}

At $T=0.760$, the Pearson correlation coefficient between the crossing time and the conversion delay is $-0.04$ for Hamiltonian evolution and $-0.32$ for Langevin evolution at $\eta=0.5$ (Appendix~\ref{app:results-checks}). In the Hamiltonian simulations, the small covariance allows fluctuations in the conversion delay to broaden the distribution of global conversion times. In the Langevin simulations, earlier crossings tend to be followed by longer conversion delays, and the resulting negative covariance offsets this broadening.

\begin{figure}[htbp]
\centering
\includegraphics[width=\linewidth]{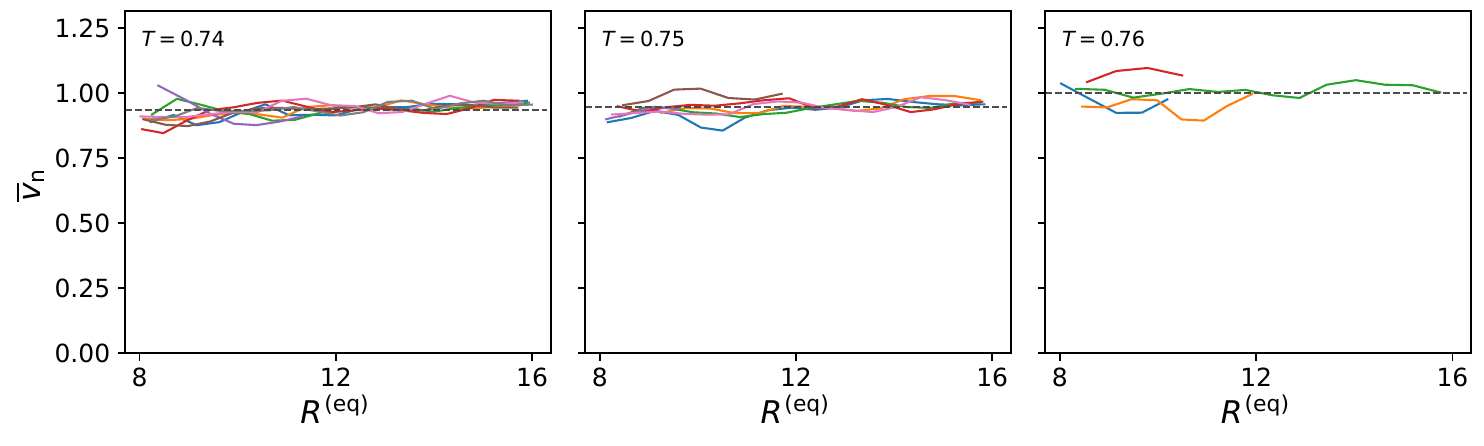}
\caption{Area-averaged normal interface speeds for Hamiltonian evolution at the three temperatures. Coloured lines and dashed averages have the same meaning as in Figure~\ref{fig:langevin-wall-speed}; the same field level, smoothing and geometric cuts are used.}
\label{fig:hamiltonian-wall-speed}
\end{figure}

To understand the shorter conversion delays in Hamiltonian evolution, we measure the bubble-wall speed using the procedure of Section~\ref{sec:results-event-sequence}. Figure~\ref{fig:hamiltonian-wall-speed} shows the resulting interface velocities. The mean speeds range from $0.93$ to $1.00$, compared with values near $0.65$ in Langevin evolution at $\eta=0.5$. In the absence of external damping, the energy released during conversion remains in the field and can contribute to wall motion and other field excitations.

At $T=0.750$, both the wall speed and the median conversion delay in Hamiltonian evolution are close to those in the weakly damped Langevin simulations at $\eta=0.1$ (Figures~\ref{fig:results-damping-delay} and~\ref{fig:hamiltonian-conversion-cdf} and Table~\ref{tab:fraction-speeds-rates}). The Hamiltonian crossing rate, however, remains higher. Thus, similar bubble growth can accompany different rates of local cluster formation.

Using the measured interface speeds in the periodic-volume growth model gives the fraction rates shown in Figure~\ref{fig:hamiltonian-langevin-rates}. At the highest temperature, the difference between the two dynamics is smaller for the fraction rate than for the crossing rate. The higher interface speed in Hamiltonian evolution accounts for part of the more rapid spatial conversion in the growth model. The corresponding fits are shown in Appendix~\ref{app:fraction-growth}.

\section{Lattice--continuum matching and theoretical comparison}
\label{sec:matching}

We compare the measured cluster-crossing rates with the thermal nucleation rate calculated in the continuum theory. The critical-bubble picture describes escape from the metastable phase through the formation of a growing bubble. Among the observables introduced in Section~\ref{sec:observables}, cluster crossing is most directly associated with this process. We focus on Langevin evolution at $\eta=0.5$ and include the Hamiltonian results for comparison.

We match the static lattice theory with nearest-neighbour interactions to the three-dimensional continuum theory in the $\overline{\mathrm{MS}}$ scheme~\cite{GouldScalar2021}. Using Eq.~\eqref{eq:bare-thermal-potential}, we express the matching relations through two loops in terms of the simulation field $\phi$,
\begin{equation}
\begin{aligned}
 h_{\lat}-h_R &=
 -\frac{gT\Sigma}{4\pi\Delta x}
 +\frac{2g\lambda T^2}{(4\pi)^2}
  \left[\ln\frac{6}{\mu_3\Delta x}+\zeta\right],\\[3pt]
 A_{\lat}-A_R &=
 -\frac{3\lambda T\Sigma}{8\pi\Delta x}
 +\frac{3\lambda^2 T^2}{(4\pi)^2}
  \left[\ln\frac{6}{\mu_3\Delta x}+\zeta\right].
\end{aligned}
\label{eq:matching-counterterms}
\end{equation}
Here $\mu_3$ is the renormalization scale and $\Sigma=3.1759115$, $\zeta=0.08848$ are the nearest-neighbour lattice constants~\cite{Laine:1998,Moore:2001af,GouldScalar2021}.

In the temperature scan we hold the bare coefficients in Eq.~\eqref{eq:results-potential} and the lattice spacing $\Delta x=0.75$ fixed. The matched coefficients $h_R$ and $A_R$ therefore vary with $T$ even at fixed renormalization scale. At $T=0.750$ and our reference scale $\mu_3=0.0125$, Eq.~\eqref{eq:matching-counterterms} gives $(h_R,A_R)=(-0.32940,0.63144)$. For the lattice-spacing scan at $T=0.750$, we keep these continuum coefficients and the renormalization scale fixed and determine $h_{\lat}$ and $A_{\lat}$ at each spacing from Eq.~\eqref{eq:matching-counterterms}.

\subsection{Critical bubble and crossing rate}
Let $\varphi_f$ denote the metastable minimum of the matched potential $V_{3,R}$ in Eq.~\eqref{eq:bare-thermal-potential}. The critical bubble is a spherically symmetric saddle satisfying
\begin{equation}
 \varphi_b''+\frac{2}{r}\varphi_b'=V_{3,R}'(\varphi_b),
 \qquad
 \varphi_b'(0)=0,\quad \varphi_b(\infty)=\varphi_f .
\end{equation}

Its action relative to the homogeneous metastable phase is
\begin{equation}
 B=4\pi\int_0^\infty \dd r\,r^2 \left[ \frac12\left(\frac{\dd\varphi_b}{\dd r}\right)^2 +V_{3,R}(\varphi_b)-V_{3,R}(\varphi_f) \right].
\end{equation}

The field normalization in Section~\ref{sec:metastable-ensembles} incorporates the factor of $1/T$ into $B$~\cite{Gleiser:1993,GouldHirvonen2021}. Defining the fluctuation operators $M_i=-\nabla^2+V_{3,R}''(\varphi_i)$ for $i=b,f$, the one-loop evaluation of the Langer rate in Eq.~\eqref{eq:results-langer-factorization} gives~\cite{Langer:1969bc,Berera:2019,GouldHirvonen2021,Ekstedt:2022orders}

\begin{equation}
 \gamma_{\rm L}=\frac{\kappa_{\eta,R}}{2\pi}\, \underbrace{\left(\frac{B}{2\pi}\right)^{3/2} \left|\frac{\det' M_b}{\det M_f}\right|^{-1/2}}_{A_{\rm stat}} \ee^{-B},\qquad
 \kappa_{\eta,R}= \sqrt{|\lambda_{-,R}|+\eta^2/4}-\eta/2 .
 \label{eq:absolute-langer-rate}
\end{equation}

The prime denotes the omission of the three translational zero modes. Replacing these modes by the coordinates of the bubble centre gives the Jacobian $(B/2\pi)^{3/2}$, while integration over the centre supplies the volume factor that cancels in the rate per unit volume~\cite{Callan:1977pt,Baacke:1993,Ekstedt:2022higher,Wang:2026ifp}. The negative eigenvalue $\lambda_{-,R}$ of $M_b$ enters both the absolute value of the determinant and the growth rate $\kappa_{\eta,R}$ of the unstable mode. We compute the critical bubble profile with \textsc{CosmoTransitions}~\cite{Wainwright2012} and the fluctuation determinant with \textsc{BubbleDet}~\cite{EkstedtBubbleDet2023}.

\begin{figure}[tbp]
\centering
\includegraphics[width=.76\linewidth]{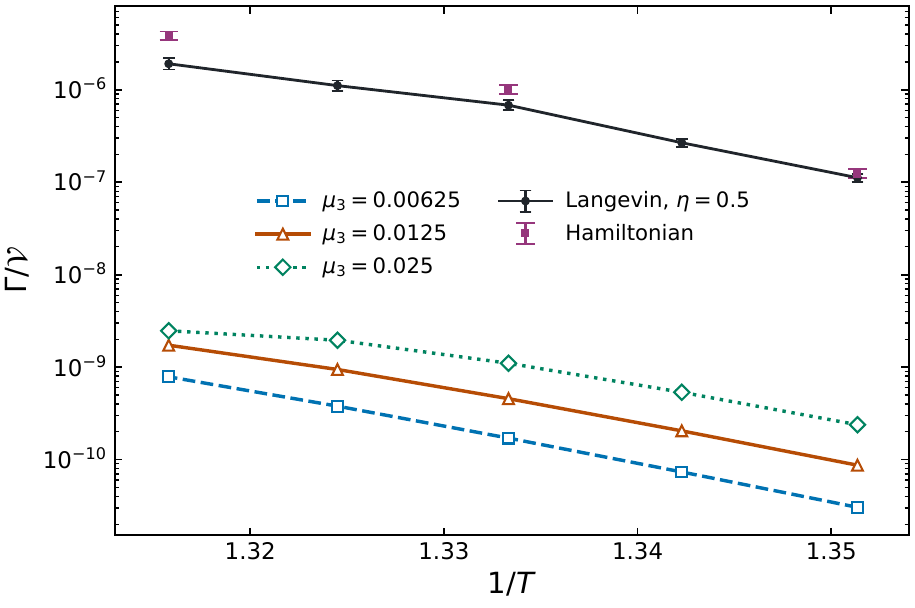}
\caption{Cluster-crossing rates per unit volume for Langevin evolution at $\eta=0.5$ (circles) and Hamiltonian evolution (squares). Error bars denote $95\%$ likelihood intervals for Langevin evolution and source-chain bootstrap intervals for Hamiltonian evolution. The three curves show the continuum one-loop nucleation rate for Langevin dynamics at $\eta=0.5$ and the indicated renormalization scales.}
\label{fig:continuum-temperature-rates}
\end{figure}

Figure~\ref{fig:continuum-temperature-rates} compares the measured crossing rates with the one-loop prediction. At the reference scale $\mu_3=0.0125$, the calculation reproduces the strong temperature dependence of the Langevin crossing rate qualitatively. The rise in the predicted rate is driven by the decrease in the critical bubble action $B$, partially offset by decreases in both $A_{\rm stat}$ and $\kappa_{0.5,R}$.
The predicted rate nevertheless lies roughly three orders of magnitude below the Langevin measurement. At $T=0.750$, the two rates per unit volume are $4.56\times10^{-10}$ and $6.81\times10^{-7}$, respectively. At all three temperatures common to the two simulations, the difference between the Hamiltonian and Langevin crossing rates is small compared with this discrepancy.

We examine the residual renormalization-scale dependence by repeating the matching and rate calculation at half and twice the reference scale~\cite{GouldKormuWeir2025,Gould:2026err,Gould:2026conv}. The scale variation affects both the magnitude and the temperature dependence of the predicted rate. At all three scales, the prediction remains well below the measured crossing rates.
At $T=0.750$, the growth rate $\kappa_{0.5,R}$ varies between $0.23$ and $0.26$, whereas the predicted nucleation rate varies by a factor of about six. Most of this scale dependence therefore originates in the statistical weight $A_{\rm stat}\ee^{-B}$. We next examine how well the matched theory describes the long-wavelength fluctuations of the metastable phase sampled in the Langevin simulations.

\subsection{Metastable fluctuations and lattice-spacing dependence}
\label{sec:survivor-static-check}

The saddle-point calculation assumes a thermal metastable phase. In the Langevin simulations, the crossing rate is inferred from the decay of the surviving population. The equal-time field spectrum of these trajectories provides a direct probe of the long-wavelength fluctuations present during the rate measurement. If relaxation within the metastable phase is sufficiently rapid compared with escape, these fluctuations are expected to approach their thermal values~\cite{Hirvonen:2026prl,Gould:2026dynamics}.

At $T=0.750$ and $\eta=0.5$, we measure the field spectrum at $t=35,43,55$ and $70$, spanning the period before and during the crossing-rate fit, which starts at $t=43$. At each time we select trajectories with $\tau_i^{\rm cl,cross}>t$, including those with no recorded crossing. After subtracting the spatial mean of each field, we average the Fourier power over the surviving trajectories and over each of the six lowest nonzero lattice-momentum shells, using the normalization of Eq.~\eqref{eq:hmc-spectrum-definition}.

For a thermal ensemble, the field rescaling $\varphi_3=\phi/\sqrt T$ relates the static propagator to the field spectrum through $G_3^{-1}(k)=T/P_{\delta\phi}(k)$. Expanding the matched potential about its metastable minimum, we define $m_0^2=V_{3,R}''(\varphi_f)$, $u=V_{3,R}'''(\varphi_f)$ and $v=V_{3,R}''''(\varphi_f)$. Through one loop, the inverse propagator in the $\overline{\mathrm{MS}}$ scheme is
\begin{equation}
\begin{aligned}
 G_3^{-1}(k)={}&k^2+m_0^2 -\frac{v m_0}{8\pi} +\frac{u^2}{8\pi m_0} -\frac{u^2}{8\pi k} \arctan\left(\frac{k}{2m_0}\right).
\end{aligned}
\end{equation}

\begin{figure}[tbp]
\centering
\includegraphics[width=.72\linewidth]{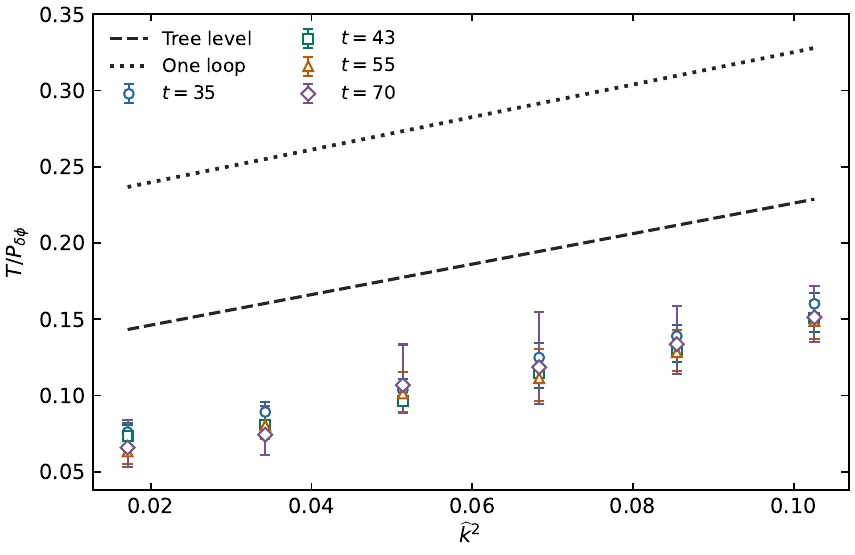}
\caption{Inverse equal-time field spectrum of trajectories that have not yet undergone cluster crossing at $T=0.750$ and $\eta=0.5$. In order of increasing time, the four samples contain 373, 248, 99 and 30 surviving trajectories. Bars are pointwise $95\%$ bootstrap intervals from resampling the original trajectories. The curves give the continuum tree-level and one-loop inverse propagators evaluated at the lattice momenta.}
\label{fig:langevin-survivor-spectrum}
\end{figure}

The term $u^2/(8\pi m_0)$ accounts for the shift of the metastable minimum. The screening mass is determined by the pole of the static propagator~\cite{GouldScalar2021,Gould:2026conv}. Figure~\ref{fig:langevin-survivor-spectrum} compares the tree-level and one-loop predictions at $\mu_3=0.0125$ with the measured inverse spectrum, evaluating both predictions at $k=\widehat k$.

The surviving trajectories exhibit more power in all six momentum shells than either perturbative calculation predicts. At the start of the fit, the power in the lowest shell is $10.22$ ($95\%$ interval $[9.28,11.21]$), compared with $5.24$ at tree level. The one-loop correction increases the inverse propagator by about $65\%$ at this momentum, further widening the discrepancy.
The excess long-wavelength power is most pronounced in trajectories approaching cluster crossing. At $t=43$, the mean power in the lowest shell is $14.39$ for trajectories that cross within the next $8.30$ time units, corresponding to one verification interval, compared with $6.78$ for those that remain uncrossed over the same period. Even the latter group exhibits more power than predicted at tree level.

We next examine whether finite lattice spacing can account for the discrepancy in the nucleation rate. We repeat the crossing measurement at four lattice spacings, holding $T=0.750$, $\eta=0.5$, the box length $L=48$ and the time step $\Delta t=0.01$ fixed. At each spacing we determine the bare potential from the same continuum parameters at $\mu_3=0.0125$ and initialize the field at its bare false minimum with zero momentum. The crossing criterion uses $c_L=c_\tau=1$ throughout. The reference bubble radius increases as the lattice is refined (Table~\ref{tab:spacing-windows}), so a cluster must reach a larger physical volume to register a crossing.

\begin{figure}[tbp]
\centering
\includegraphics[width=.96\linewidth]{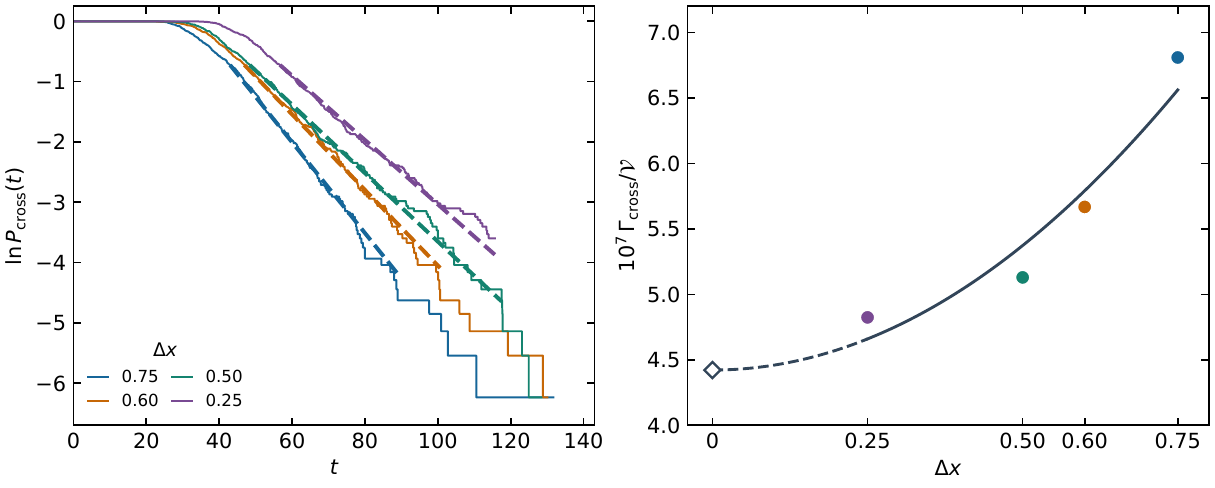}
\caption{Langevin cluster crossings at $T=0.750$, $\eta=0.5$ and $L=48$ for four lattice spacings. Left: logarithm of the crossing survival probability. Dashed segments indicate the fitted slopes over the intervals in Table~\ref{tab:spacing-windows}. Right: crossing rates per unit volume and a quadratic fit in $\Delta x$. The dashed continuation gives the extrapolation to zero spacing (open diamond). Statistical intervals for the measured rates are listed in Table~\ref{tab:spacing-windows}.}
\label{fig:spacing-extrapolation}
\end{figure}

As the lattice is refined, the crossing survival curves shift to later times, consistent with the increase in the reference bubble volume. The measured crossing rates decrease monotonically, with a smaller change between the two finest lattices (Figure~\ref{fig:spacing-extrapolation}). Motivated by this apparent flattening, we estimate the zero-spacing rate using the empirical form
\begin{equation}
 \gamma_{\rm cl,cross}(\Delta x) =\gamma_0+c(\Delta x)^2 .
\end{equation}

At fixed volume and time step, this gives $\gamma_0\simeq4.4\times10^{-7}$. Omitting the coarsest lattice changes the estimate to $4.6\times10^{-7}$. The extrapolated rate remains about three orders of magnitude above the one-loop prediction at the reference scale. The lattice-spacing dependence observed over this range therefore accounts for only a small part of the discrepancy.

\section{Conclusions and discussion}
\label{sec:conclusion}

We have followed false-vacuum decay in three spatial dimensions, from the appearance of a growing bubble to the conversion of a substantial fraction of the system. By recording both events on the same trajectories, we can assess how accurately the decay rate inferred from the spatially averaged field reflects the formation of growing bubbles.

Our Langevin simulations, performed at a fixed damping coefficient $\eta=0.5$ across a temperature scan, show that survival curves extracted from cluster crossing and global conversion yield decay rates agreeing to within a few percent over the fitted intervals. This agreement persists even at the highest temperature, where the median conversion delay is more than four times the characteristic crossing time. A constant delay shifts an exponential survival curve in time without changing its logarithmic slope. The spread of global conversion times depends on both the variance of the delay and its covariance with the crossing time. Within Langevin dynamics, temperature and damping affect the two stages of decay differently. As the temperature rises, the characteristic time for a growing cluster to appear decreases much more rapidly than the subsequent conversion delay, consistent with the weak temperature dependence of the measured wall speed. Varying damping at fixed temperature has a stronger impact on bubble expansion. Reducing $\eta$ from $0.5$ to $0.1$ accelerates bubble expansion and shortens the conversion delay, while the crossing rate shows only a modest enhancement, far smaller than the prediction based on the growth rate of the unstable mode alone. Over the same range, the rate inferred from the spatial fraction decreases, illustrating that independent wall-speed measurements are essential when extracting nucleation rates from phase-conversion progress~\cite{Ramos:1999,BergDubey:2008}.

To examine the role of the thermal bath, we study Hamiltonian evolution initialized from metastable thermal ensembles. Using the auxiliary stochastic method described earlier, we estimate the probability that a field configuration returns to the metastable phase before reaching the stable phase. We use this probability to sample a softly constrained ensemble via hybrid Monte Carlo and subsequently reweight the ensemble to approximate a hard constraint. The resulting Hamiltonian cluster-crossing rates are comparable to those of Langevin evolution at $\eta=0.5$, but exhibit a steeper temperature dependence. 
At the lowest temperature, where the crossing rates are closest, bubble walls move faster and the median conversion delay is shorter under Hamiltonian evolution. At the highest temperature, the Hamiltonian crossing rate reaches roughly twice the Langevin value, while the fitted Hamiltonian global-conversion rate is about $20\%$ lower than the corresponding crossing rate. The two dynamics also differ in the spread of conversion times. Under Hamiltonian evolution, fluctuations in the conversion delay broaden the distribution of global conversion times relative to that of crossing times. In the full Langevin ensemble, earlier crossings tend to be followed by longer delays, and this negative correlation more than offsets the broadening.

At the reference renormalization scale, the matched one-loop calculation captures the qualitative temperature dependence of the Langevin crossing rate. At $T=0.750$, however, the predicted rate lies roughly three orders of magnitude below the measured value, and this discrepancy persists after lattice refinement and empirical zero-spacing extrapolation. Surviving Langevin trajectories also display stronger long-wavelength fluctuations than perturbation theory predicts, especially those that undergo cluster crossing shortly afterward. At the lowest measured momentum, the one-loop correction increases the inverse propagator and further widens the discrepancy with the measured spectrum. The convergence of perturbative nucleation-rate calculations has been examined in related scalar models, where better agreement between lattice and perturbative results is obtained at weaker coupling~\cite{Ekstedt:2022conv,GouldKormuWeir2025, Gould:2026err,Gould:2026conv}. Independent measurements of the equilibrium weight of critical configurations, for example via expanded-ensemble sampling~\cite{Hallfors:2025,Zhou:2026}, would help disentangle how much of the discrepancy arises from the free-energy cost of critical bubble formation.

More broadly, tracking bubble formation and growth on shared trajectories provides a practical way to determine when the decay rate inferred from the spatial mean serves as a reliable proxy for the local nucleation rate and when post-nucleation growth dynamics must be resolved separately.

\acknowledgments

We thank Jingwei Wang and Renhui Qin for insightful discussions on the nucleation rate calculation within Langer's theory. This work is supported by the National Natural Science Foundation of China (NSFC) under Grants Nos. 12322505, 12547101, 12675130, and Fundamental Research Funds for the Central Universities Grant No. 2026CDJZKPT-10. L.B. also acknowledges Chongqing Natural Science Foundation under Grant
No. CSTB2024NSCQ-JQX0022.

\appendix

\section{Langevin integration and the connected-cluster criterion}
\label{app:cluster-implementation}

Each BAOAB step begins with two successive half-steps,
\[
 B:\quad \pi_{\bm n}\leftarrow\pi_{\bm n}+\frac{\Delta t}{2}
 \big[(\nabla_{\lat}^2\phi)_{\bm n}-V_{\lat}'(\phi_{\bm n})\big],
 \qquad A:\quad \phi_{\bm n}\leftarrow\phi_{\bm n}+\frac{\Delta t}{2}\pi_{\bm n}.
\]
In this convention the central $O$ step is sampled exactly as
\begin{equation}
 \pi_{\bm n}\longmapsto
 \ee^{-\eta\Delta t}\pi_{\bm n} +\sqrt{\frac{T}{(\Delta x)^3}\big(1-\ee^{-2\eta\Delta t}\big)}\,R_{\bm n},
 \qquad R_{\bm n}\sim\mathcal N(0,1),
 \label{eq:ou-update}
\end{equation}
with independent standard Gaussian variates at each site and step.
We then repeat the $A$ and $B$ half-steps in that order, evaluating the final force at the updated field.

\subsection{Reference scales, entry and tracking}
\label{app:cluster-entry}

We identify clusters in the unsmoothed field and require the reference radius defined in Section~\ref{sec:excursion-components} to satisfy $R_\star/\Delta x\ge4$. The corresponding reference volume $\vol_\star$ determines the integer entry window,
\begin{equation}
 n_{\min}=\max\!\left(1,\left\lceil
 \frac{c_L^3\vol_\star}{(\Delta x)^3}\right\rceil\right),\qquad
 n_{\max}=\max\!\left(n_{\min},\left\lceil
 \frac{\alpha_{\max}c_L^3\vol_\star}{(\Delta x)^3}\right\rceil\right).
 \label{eq:cluster-entry-window}
\end{equation}

A component is eligible for entry if $n_{\min}\le |C_a|\le n_{\max}$, $|C_a|/N^3\le f_{\max}$, and it has no nonzero winding around the periodic box. We determine the winding by checking the consistency of unwrapped lattice coordinates along closed paths. This distinguishes a compact cluster crossing a periodic boundary from one that winds around the box. These restrictions apply only at entry.

For entry, tracking and growth confirmation we use
\begin{equation}
 \alpha_{\max}=5,\quad f_{\max}=0.10,\quad
 \epsilon_{\rm ov}=0.20,\quad f_{\rm ret}=0.35,\quad
 g_{\rm grow}=1.50.
 \label{eq:tracking-parameters}
\end{equation}

To follow clusters that temporarily shrink below the entry size, we retain individual components containing at least
\begin{equation}
 n_{\rm pre}=\max\!\left(8,\left\lfloor 0.05\,\frac{\vol_\star}{(\Delta x)^3}\right\rfloor\right)
 \label{eq:tracking-prefilter}
\end{equation}
sites at each measurement. This cutoff is independent of the entry-size factor $c_L$ and is applied before summing the volumes of descendant components.

Let $S_a$ denote the most recently observed set of sites belonging to a parent component and $C_b(t_j)$ a component at the current measurement. Writing $I_{ab}=|S_a\cap C_b(t_j)|$, we associate the two components when
\begin{equation}
 I_{ab}>0,\qquad
 \max\!\left(\frac{I_{ab}}{|S_a|},
              \frac{I_{ab}}{|C_b(t_j)|}\right)\ge\epsilon_{\rm ov}.
 \label{eq:lineage-overlap}
\end{equation}

A component inherits the lineage labels of all associated parents. A merger occurs when several parents share a descendant, while a split occurs when a parent has several descendants. Both processes can occur within the same measurement interval. An eligible component initiates a new lineage only if it inherits no active label. The size of each lineage is then calculated from its distinct descendants using Eq.~\eqref{eq:lineage-size}.

To allow for temporary fluctuations in cluster size, we introduce a retention threshold
\begin{equation}
 n_{\rm ret}=\max(1,\lfloor f_{\rm ret}n_{\min}\rfloor).
 \label{eq:tracking-retain}
\end{equation}
A lineage terminates if its size falls below $n_{\rm ret}$ at three successive observations with a detected descendant, or if no descendant is found at four consecutive measurements.

During a temporary loss, we retain the last observed geometry of the lineage for possible reconnection using Eq.~\eqref{eq:lineage-overlap}. We omit missing observations from the volume averages and leave the count of low-size observations unchanged. If at least one descendant remains visible, only the observed descendants enter the subsequent tracking.

\subsection{Growth confirmation and event selection}
\label{app:cluster-confirmation}

The negative radial mode of the reference saddle satisfies
\begin{equation}
 \left[-\frac{\dd^2}{\dd r^2}+V_{\lat}''(\phi_\star(r))\right]u_-(r)
 =\lambda_-u_-(r),\qquad u_-(0)=u_-(\infty)=0,
 \label{eq:reference-negative-mode}
\end{equation}
where $u_-=r\,\delta\phi_-$ and $\lambda_-<0$ is the lowest eigenvalue. Linearizing the deterministic equation of motion about the reference profile gives
\begin{equation}
 \ddot a_-+\eta\dot a_-+\lambda_-a_-=0,
\end{equation}
where $a_-$ is the amplitude of the unstable mode. The growing solution $a_-\propto\exp(\kappa_\eta t)$ yields the characteristic time used in Eq.~\eqref{eq:confirmation-timescale}.

At measurement intervals $\delta t_{\rm m}$, the minimum verification time is
\begin{equation}
 \tau_{\rm hold}^{\rm min}
 =\delta t_{\rm m}\max\!\left(
 1,\left\lceil\frac{\tau_{\rm hold}}{\delta t_{\rm m}}\right\rceil
 \right).
 \label{eq:tracking-hold-frames}
\end{equation}
Temporary losses count towards the elapsed time. Confirmation requires an observed descendant satisfying the growth condition in Eq.~\eqref{eq:cluster-confirmation}.

The entry time of the first confirmed lineage defines the crossing time (Section~\ref{sec:excursion-components}). After confirmation we identify the largest component independently at each measurement. Figures~\ref{fig:results-temperature-growth} and~\ref{fig:results-damping-growth} give the number of contributing trajectories at each time.

\section{Event statistics and spatial conversion}
\label{app:results-checks}
\label{sec:results-fit-windows}
\label{app:hamiltonian-rate-checks}
\subsection{Event-time fits and systematic checks}
\label{app:event-time-fits}

We select approximately linear intervals of the crossing log-survival curves. For each endpoint, we take the first time at which global survival falls to or below the same level. If the lower level is never reached, the global fit ends at the last observation.

For exponential survival in $(t_1,t_2]$, the maximum-likelihood rate per unit volume is
\begin{equation}
 \widehat\gamma_X=
 \frac{\displaystyle\sum_i
 \bm 1[t_1<\tau_i^X\le t_2]}
 {\displaystyle\vol\sum_i
 \left[\min(\tau_i^X,t_2)-t_1\right]_+},
 \label{eq:event-rate-estimator}
\end{equation}
where $[x]_+=\max(x,0)$. The numerator counts events of type $X$ and the denominator is the box volume times the total time at risk in the interval~\cite{Epstein:1960}.

Table~\ref{tab:event-fit-windows} gives the intervals for the temperature and damping scans. Some variation of the logarithmic slope remains within these intervals, particularly for Langevin global conversion at $T=0.755$ and Hamiltonian evolution at $T=0.740$ and $0.750$.

\begin{table}[tbp]
\centering
\small
\begin{tabular}{cccccc}
\toprule
Dynamics & $T$ & $\eta$ & Crossing & Global conversion & Events (C/G) \\
\midrule
L & 0.740 & 0.5 & $(53,284]$ & $(80.05,300]$ & 375/374 \\
L & 0.745 & 0.5 & $(40,180]$ & $(66.25,200]$ & 389/385 \\
L & 0.750 & 0.5 & $(43,89]$ & $(67.25,115.85]$ & 243/242 \\
L & 0.755 & 0.5 & $(36,64]$ & $(58.50,85.45]$ & 230/230 \\
L & 0.760 & 0.5 & $(33,49]$ & $(53.50,69.30]$ & 192/192 \\
\midrule
L & 0.750 & 0.1 & $(80,120]$ & $(98.55,134.15]$ & 200/200 \\
L & 0.750 & 1.0 & $(70,120]$ & $(105.65,140]$ & 167/147 \\
\midrule
H & 0.740 & 0 & $(22,188]$ & $(41.50,206.30]$ & 328/328 \\
H & 0.750 & 0 & $(12,31]$ & $(29.45,49.90]$ & 317/316 \\
H & 0.760 & 0 & $(8.80,13]$ & $(22.50,27.85]$ & 270/270 \\
\bottomrule
\end{tabular}
\caption{Fit intervals at $\Delta x=0.75$ for Langevin (L) and Hamiltonian (H) evolution. The last column counts crossings (C) and global conversions (G) within their respective intervals.}
\label{tab:event-fit-windows}
\end{table}

For Langevin evolution, we obtain $95\%$ confidence intervals from the likelihood ratio with the fitting interval held fixed~\cite{Epstein:1960,Wilks:1938}. For Hamiltonian evolution, we generate 2000 bootstrap replicates by resampling circular blocks of 32 consecutive candidate records within each of the four source HMC chains~\cite{Kunsch:1989,Politis:1992}. The blocks include rejected candidates, and each retained field carries its associated real-time trajectory. This preserves the pairing of the two event times and accounts for correlations inherited from the source chains. We report the 2.5th and 97.5th percentiles of the resulting rate estimates.

For each Hamiltonian replicate we also take the ratio of the global and crossing rates in the fixed intervals of Table~\ref{tab:event-fit-windows}. The $95\%$ intervals for $\widehat\gamma_{\rm glob}/\widehat\gamma_{\rm cl,cross}$ are $[0.984,1.012]$, $[0.880,0.969]$ and $[0.724,0.901]$ at $T=0.740$, $0.750$ and $0.760$, respectively. The interval includes unity only at the lowest temperature.

At $c_L=c_\tau=1$ and $\Delta x=0.75$, all selected clusters satisfy the growth requirement at the earliest allowed confirmation time. The corresponding delays are $4.40$, $8.30$ and $14.25$ for Langevin evolution at $\eta=0.1$, $0.5$ and $1.0$, respectively, and $3.65$ for Hamiltonian evolution.

\label{sec:results-criterion-sensitivity}
\paragraph{Dependence on the cluster criterion.}
At $T=0.750$ and $\eta=0.5$, we vary $c_L\in\{0.8,1.0,1.2\}$ and $c_\tau\in\{0.5,1.0,2.0\}$ on the same trajectories. All nine combinations select 511 confirmed histories. Increasing $c_L$ from $0.8$ to $1.2$ lowers $10^7\widehat\gamma_{\rm cl,cross}$ from $7.22$ to $6.52$ over the common interval $(43,89]$. A larger entry volume delays the identification of growing clusters and changes the events included in the fit. At fixed $c_L$, varying $c_\tau$ changes the confirmation times while leaving the selected crossing times unchanged.

At $c_L=1$, choosing $c_\tau=2,1,0.5$ for $\eta=0.1,0.5,1.0$, respectively, gives comparable minimum verification times of $8.75$, $8.30$ and $7.15$. Only crossings after the fit intervals change, leaving the three fitted rates unchanged.

\begin{figure}[tbp]
\centering
\includegraphics[width=.96\linewidth]{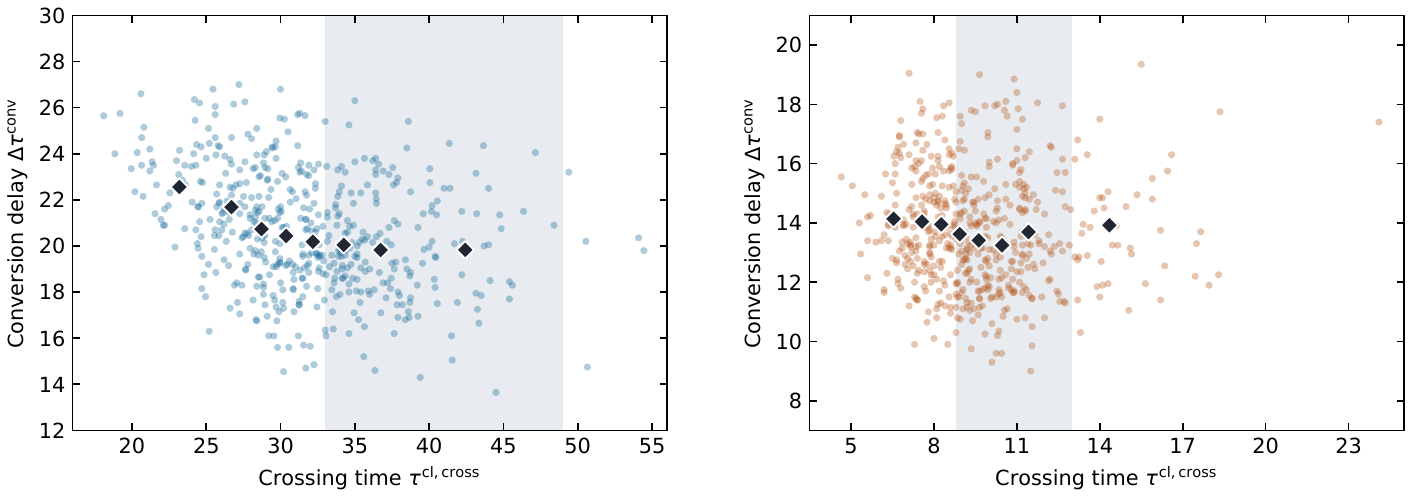}
\caption{Conversion delay versus crossing time at $T=0.760$ for Langevin evolution at $\eta=0.5$ (left) and Hamiltonian evolution (right). Each point represents one trajectory. Diamonds give the means of both quantities in eight equal groups ordered by crossing time. Shading marks the crossing-rate fit intervals.}
\label{fig:cross-delay-correlation}
\end{figure}

\paragraph{Correlations between crossing and conversion.}
At $T=0.760$, both events occur on every trajectory in the two ensembles of Figure~\ref{fig:cross-delay-correlation}. In Langevin evolution at $\eta=0.5$, the mean delay decreases with crossing time among the earliest crossings and then levels off. The Pearson coefficient is $-0.32$ for all 512 trajectories and $-0.02$ for the 192 with crossings in the fit interval $(33,49]$. The negative correlation in the full sample thus mainly reflects early crossings. In Hamiltonian evolution the coefficient is $-0.04$ over all 544 trajectories.

For the full Hamiltonian sample, the standard deviation increases from $2.43$ for crossing to $3.05$ for global conversion. In the Langevin sample, the negative covariance term in Eq.~\eqref{eq:conversion-time-variance} more than offsets the variance of the delay, so the standard deviation falls from $5.86$ to $5.60$. These widths describe the full distributions, whereas the fitted rates probe the slopes within the intervals in Table~\ref{tab:event-fit-windows}.

\paragraph{Lattice-spacing scan.}\label{app:spacing-fits}
At $\Delta x=0.75$, the number of surviving trajectories falls from 248 to five out of 512 during the crossing fit. On finer lattices we use the first measurements at which the number of survivors falls to or below each of these values. At $\Delta x=0.25$, all 498 confirmed crossings have a verification delay of $24.35$. The run ends at $t=140$, so the latest crossing that can be confirmed is at $t=115.65$. We end the fit there with 14 survivors.

\begin{table}[!b]
\centering\small
\begin{tabular}{cccccc}
\toprule
$\Delta x$ & $R_\star$ & Crossing window & Events & $10^7\widehat\gamma_{\rm cl,cross}$ & $95\%$ interval\\
\midrule
0.75 & 4.88 & $(43.00,89.00]$ & 243 & 6.81 & $[5.99,7.70]$\\
0.60 & 5.35 & $(46.95,100.65]$ & 243 & 5.67 & $[4.98,6.41]$\\
0.50 & 5.82 & $(48.40,117.50]$ & 243 & 5.13 & $[4.51,5.80]$\\
0.25 & 8.79 & $(56.70,115.65]$ & 234 & 4.82 & $[4.23,5.47]$\\
\bottomrule
\end{tabular}
\caption{Reference bubble radius in simulation length units, fit window and crossing rate at each spacing. Rates and likelihood intervals are in units of $10^{-7}$. Each ensemble contains 512 trajectories.}
\label{tab:spacing-windows}
\end{table}

Ending all four fits at 14 survivors preserves the ordering of the rates. With the windows in Table~\ref{tab:spacing-windows} held fixed, independent bootstrap resampling of whole trajectories in the two finest ensembles gives a $95\%$ interval of $[0.78,1.14]$ for the ratio of the crossing rate at $\Delta x=0.25$ to that at $\Delta x=0.50$.

\subsection{Interface speeds and the spatial-fraction fit}
\label{app:fraction-growth}

To evaluate Eq.~\eqref{eq:wall-normal-speed}, we smooth $\phi$ and $\pi$ with a periodic Gaussian of width $\sigma=\Delta x=0.75$. We represent the surface delta function by a normalized Gaussian $\delta_w$ of width $w=0.12$ in field space. The area-weighted mean normal speed is then
\begin{equation}
 \overline v_{\rm n}=
 \frac{\displaystyle\sum_{\bm n\in\Omega}
 \delta_w(\phi_{\sigma,\bm n}-\phi_{\rm th})\,\pi_{\sigma,\bm n}}
 {\displaystyle\sum_{\bm n\in\Omega}
 \delta_w(\phi_{\sigma,\bm n}-\phi_{\rm th})\,
 |(\nabla\phi_\sigma)_{\bm n}|}.
 \label{eq:wall-speed-lattice}
\end{equation}
Here $\Omega$ contains the largest connected component of the smoothed above-threshold field and its neighbours up to two lattice spacings along each coordinate axis. We compute the gradients in Eq.~\eqref{eq:wall-speed-lattice} by Fourier differentiation.

To isolate a compact, expanding bubble, we require $8\le R^{\rm(eq)}\le16$, $\overline v_{\rm n}>0$ and at least $80\%$ of the above-threshold sites to belong to the largest component. We unwrap the coordinates about its periodic centre and require a ratio of largest to smallest principal gyration radius of at most $1.5$ and a maximum axial extent below $40$ in simulation units. The area used for the geometric cut, evaluated with centred differences, must be at most $1.5\times4\pi[R^{\rm(eq)}]^2$.

The ten saved trajectories at each parameter point include random selections and diagnostic examples. We average over qualifying measurements within each trajectory and give equal weight to trajectories with at least four such measurements.

\begin{table}[!htbp]
\centering
\begin{tabular}{ccccc}
\toprule
Dynamics & $T$ & $\eta$ & Samples & $v$ (mean $\pm$ SD) \\
\midrule
L & 0.740 & 0.5 & 8 & $0.632\pm0.012$ \\
L & 0.745 & 0.5 & 8 & $0.638\pm0.024$ \\
L & 0.750 & 0.5 & 6 & $0.653\pm0.018$ \\
L & 0.755 & 0.5 & 6 & $0.672\pm0.039$ \\
L & 0.760 & 0.5 & 3 & $0.662\pm0.027$ \\
L & 0.750 & 0.1 & 5 & $0.901\pm0.009$ \\
L & 0.750 & 1 & 7 & $0.429\pm0.016$ \\
H & 0.740 & 0 & 8 & $0.934\pm0.006$ \\
H & 0.750 & 0 & 7 & $0.947\pm0.020$ \\
H & 0.760 & 0 & 4 & $1.000\pm0.055$ \\
\bottomrule
\end{tabular}
\caption{Interface speeds used in the periodic-volume fraction fits. The sample count is the number of trajectories with at least four qualifying frames, out of ten saved trajectories. SD is the spread of their time-averaged speeds.}
\label{tab:fraction-speeds-rates}
\end{table}

Growth in a finite box depends on the relative nucleation and expansion times~\cite{Rikvold:1994,BergDubey:2008}. To include the periodic geometry, we replace the unbounded spherical volume in the KJMA expression by
\begin{equation}
 V_{\rm per}(R)=\int_{[-L/2,L/2]^3}\bm 1[|\bm r|<R]\,\dd^3r,
 \qquad L=48,
 \label{eq:periodic-growth-volume}
\end{equation}
where $\bm r$ is the minimum-image displacement from a nucleus. For homogeneous Poisson nucleation at constant rate $\gamma_{\rm frac}$ and radial speed $v$, the untransformed probability is
\begin{equation}
 p_{\rm F}(t)=\exp[-\gamma_{\rm frac}J(t-t_0;v)],\qquad
 J(a;v)=\int_0^a V_{\rm per}(vs)\,\dd s \quad(a\ge0),
 \label{eq:finite-kjma}
\end{equation}
with $p_{\rm F}=1$ for $t<t_0$. The product $\gamma_{\rm frac}J$ is the expected number of nucleation events whose fronts could have reached a given point. The Poisson probability of zero such events gives $p_{\rm F}$. For $va<L/2$, $J=\pi v^3a^4/3$, recovering Eq.~\eqref{eq:kjma-reference}. Once $va>\sqrt{3}L/2$, the growth volume fills the box and $\dd J/\dd a=\vol$. The logarithmic slope of $p_{\rm F}$ is then $-\vol\gamma_{\rm frac}$, set by the waiting time for nucleation anywhere in the box. We evaluate $J$ by midpoint integration of $(a-|\bm r|/v)_+$ over a $128^3$ grid in the periodic cube.

Bulk fluctuations also move sites across the field threshold. We account for their average contribution through
\begin{equation}
 f_{\FV}^{\rm fit}(t)=f_{\rm T}+(f_{\rm F}-f_{\rm T})p_{\rm F}(t).
 \label{eq:fraction-bulk-correction}
\end{equation}
Here $f_{\rm F}$ and $f_{\rm T}$ are the fractions of sites below the threshold in the metastable and converted bulk regions, respectively. We estimate $f_{\rm F}$ from the median of $f_{\FV}(t)$ before it first falls below $0.98$. To estimate $f_{\rm T}$, we remove six successive layers of boundary sites from the smoothed above-threshold region by nearest-neighbour erosion. We measure the fraction of remaining sites whose unsmoothed field lies below the threshold. We use the available configurations closest to global conversion and to five and ten time units later, requiring at least 1000 interior sites. We average first within each trajectory and then over trajectories.

\begin{figure}[htbp]
\centering
\includegraphics[width=.93\linewidth]{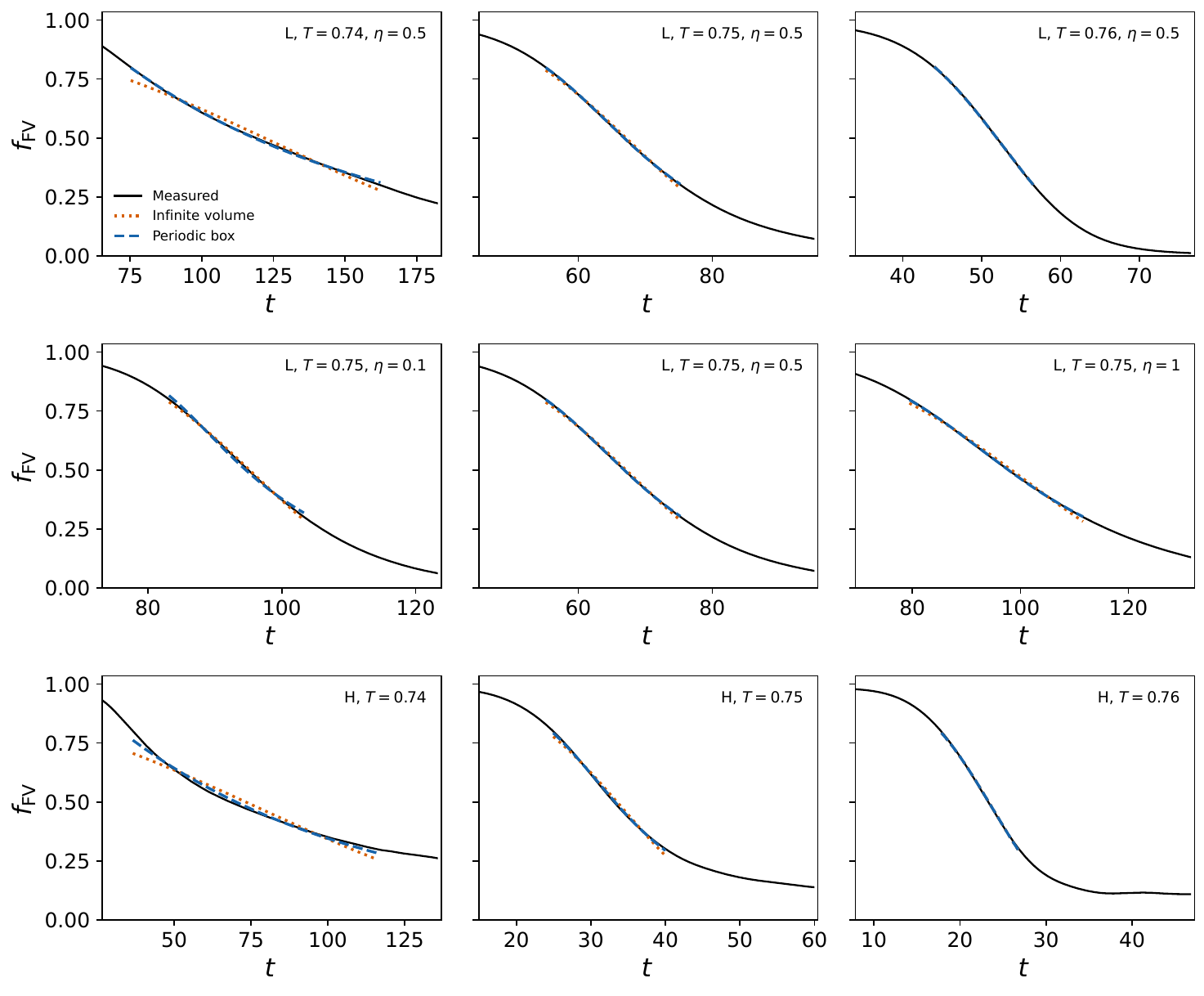}
\caption{Measured false-vacuum fractions (black) and fits for periodic (blue dashed) and infinite (orange dotted) volumes. From top to bottom the rows show the Langevin temperature scan, the Langevin damping scan and the Hamiltonian temperature scan.}
\label{fig:fraction-kjma-shape}
\end{figure}

With $v$, $f_{\rm F}$ and $f_{\rm T}$ fixed, we fit $\gamma_{\rm frac}$ and the time offset $t_0$ by minimizing the sum of squared residuals in $f_{\FV}(t)$ over $0.30<f_{\FV}(t)<0.80$. Figure~\ref{fig:fraction-kjma-shape} compares the two growth models at the same speeds and over the same intervals. The curves differ most at low temperature, where a bubble can expand across the box in a small fraction of the characteristic nucleation time. At $T=0.750$ and $\eta=0.1$, the curves are similar, yet the periodic model gives a formation rate more than three times that inferred from the infinite-volume model.

The fraction-rate bars span the values obtained by refitting at the smallest and largest retained trajectory-mean speeds. At low temperature this range is small because the fit approaches the regime in which the logarithmic slope of $p_{\rm F}$ is independent of $v$.

\FloatBarrier
\section{Metastable HMC sampling and hard-ensemble preparation}
\label{app:hmc-preparation}

\subsection{Auxiliary dynamics and restricted sampling}
\label{app:hmc-soft-balance}
\label{app:hmc-hard-export}

The collective variable used in Section~\ref{sec:results-metastable-ensembles} is
\begin{equation}
 \begin{aligned}
 S[\phi]&=\max_{\bm n}(\widetilde\phi_{\bm n}-\phi_{\FV}),\\
 \widetilde\phi_{\bm n}&=\sum_{d_1,d_2,d_3=-9}^{9}
 w_{d_1}w_{d_2}w_{d_3}\phi_{\bm n+\bm d},\qquad
 w_d=\frac{\exp(-d^2/18)}{\sum_{j=-9}^{9}\exp(-j^2/18)}.
 \end{aligned}
 \label{eq:hmc-aux-smoothing}
\end{equation}
The periodic Gaussian kernel has width $3\Delta x$ and extends to $9\Delta x$ along each axis.
With $F_{\bm n}=-(\Delta x)^{-3}\partial\mathcal U_{\lat}/\partial\phi_{\bm n}$, the stochastic Heun update reads
\begin{equation}
 \begin{aligned}
 \phi^{\rm p}_{\bm n}&=\phi_{\bm n}+\delta s F_{\bm n}(\phi)
       +\sqrt{2T\delta s/(\Delta x)^3}\,\xi_{\bm n},\\
 \phi^{\rm new}_{\bm n}&=\phi_{\bm n}
       +\frac{\delta s}{2}\left[F_{\bm n}(\phi)+F_{\bm n}(\phi^{\rm p})\right]
       +\sqrt{2T\delta s/(\Delta x)^3}\,\xi_{\bm n}.
 \end{aligned}
 \label{eq:hmc-aux-heun}
\end{equation}
The predictor and corrector use the same standard Gaussian variate $\xi_{\bm n}$ at each site within a step. The variates are independent across sites and steps. We use $\delta s=0.01$ and check the stopping conditions initially and every ten steps thereafter. We write $q(\phi)=q_A^{\rm aux}[\phi]$ for the first-hit return probability of this discretized auxiliary process.

The four source chains use independent random-number streams. Chain 0 starts from $\phi=\phi_{\FV}$. Chains 1, 2 and 3 start from Gaussian free-field configurations with fluctuation amplitudes multiplied by $0.7$, $1.0$ and $1.3$, respectively. Before this multiplication, the Fourier covariance is $T/(\widehat k^2+m_{\FV}^2)$ in the normalization of Eq.~\eqref{eq:hmc-spectrum-definition}, where $m_{\FV}^2=V_{\lat}''(\phi_{\FV})$. Each starting field is checked to lie in $A$.

Each HMC proposal refreshes the fictitious momenta with independent Gaussian components of variance $T/(\Delta x)^3$. The Forest--Ruth integrator uses step $0.04$~\cite{Forest:1990symplectic,Yoshida:1990}. Its number of steps is chosen uniformly from the integers 8--16 at $T=0.740$ and 8--64 at $T=0.750$ and $0.760$, independently of the current field. The Metropolis acceptance probability~\cite{Metropolis:1953,Hastings:1970} is $\min\{1,\exp[-\Delta\mathcal H_{\lat}/T]\}$. Momentum reversal defines the reverse phase-space proposal, and the fictitious momenta are discarded after the update. Reversibility, volume preservation and the Metropolis test give a configurational kernel $K_0$ satisfying~\cite{Duane:1987hmc}
\begin{equation}
 \rho_0(\phi)K_0(\phi,\dd\phi')
 =\rho_0(\phi')K_0(\phi',\dd\phi),\qquad
 \rho_0(\phi)=Z_0^{-1}\ee^{-\mathcal U_{\lat}(\phi)/T}.
 \label{eq:hmc-base-balance}
\end{equation}
Each integration length gives a reversible kernel, and their field-independent mixture preserves this relation.

For $\phi'\ne\phi$, acceptance of the original proposed field on an auxiliary $A$ first hit gives
\begin{equation}
 K_{\rm soft}(\phi,\dd\phi')=K_0(\phi,\dd\phi')q(\phi').
 \label{eq:hmc-soft-kernel}
\end{equation}
With $Z_q=\int\rho_0(\phi)q(\phi)\,\mathcal D\phi$, the corresponding probability flux obeys
\begin{align}
 \rho_{\rm soft}(\phi)K_{\rm soft}(\phi,\dd\phi')
 &=\frac{\rho_0(\phi)}{Z_q}q(\phi)K_0(\phi,\dd\phi')q(\phi')\nonumber\\
 &=\frac{\rho_0(\phi')}{Z_q}q(\phi')K_0(\phi',\dd\phi)q(\phi)
 =\rho_{\rm soft}(\phi')K_{\rm soft}(\phi',\dd\phi).
 \label{eq:hmc-soft-balance}
\end{align}
The remaining probability leaves the field unchanged and satisfies detailed balance on the diagonal. Hence the soft density is invariant. One independent first-hit outcome implements the factor $q(\phi')$ directly.

Rejected proposals retain the previous field with its full multiplicity in the chain. We continue each auxiliary trajectory until it reaches a stopping region.

\paragraph{Candidate selection.}
After discarding the first 1000 proposals of each chain, we select candidates with equal total weight from each of the four chains. At $T=0.740$, the 1024 candidates have equal selection weights. At $T=0.760$, we use all 5720 available records.

At $T=0.750$, we divide the 1430 available records in each chain into 512 groups of two or three and select one candidate per group. A candidate from a group of two represents fewer records. To give the original records equal weight, we adjust the retention probability in Eq.~\eqref{eq:hard-acceptance} to
\begin{equation}
 a_j=
 \begin{cases}
 \displaystyle\frac{f_j}{2\widehat q_{A,j}},
 & \widehat q_{A,j}>1/2,\\[4pt]
 0, & \widehat q_{A,j}\le1/2,
 \end{cases}
 \label{eq:hmc-design-thinning}
\end{equation}
where $f_j=2/3$ for groups of two and $f_j=1$ for groups of three. All retained configurations carry equal weight in the real-time analysis. Repeated occurrences of a field may share the same auxiliary trials.

\paragraph{Estimating the return probability.}
For $S_A<S<S_B$, we start with 64 independent auxiliary trials and add 192 if the first confidence interval contains $1/2$. At $T=0.750$ and $0.760$, candidates with unfinished first-stage trials also receive further sampling. We include all trials in $\widehat q_A=n_A/N_{\rm aux}$ once every trajectory has reached a stopping region.

We use Clopper--Pearson binomial intervals~\cite{Clopper:1934}. For $k$ returns to $A$ in $n$ completed trials, define
\begin{equation}
 I_\alpha(k,n)=\left[
 B^{-1}_{\alpha/2}(k,n-k+1),\,
 B^{-1}_{1-\alpha/2}(k+1,n-k)
 \right],
 \label{eq:hmc-cp-interval}
\end{equation}
where $B^{-1}_p(a,b)$ denotes the $p$ quantile of a beta distribution, with lower endpoint zero for $k=0$ and upper endpoint one for $k=n$. At $T=0.740$, a $95\%$ interval determines whether we add trials. For the final classification, we construct separate $97.5\%$ intervals for the first 64 trials and, where available, the next 192. We take their intersection, or the smallest interval containing both if they are disjoint, and extend the result if necessary to include the pooled estimate. For candidates with only 64 trials, we use the first $97.5\%$ interval alone. The union bound gives at least $95\%$ pointwise coverage for this construction.

At $T=0.750$ and $0.760$, we use $I_{0.05}$ for the accumulated 64 or 256 trials. Its $95\%$ coverage is nominal under this adaptive allocation. Finite sampling affects both the classification and the retention probability in Eq.~\eqref{eq:hmc-approx-hard-density}. The last column of Table~\ref{tab:hmc-initial-ensembles} counts retained configurations whose intervals contain $1/2$.

\subsection{Static observables and sampling checks}
\label{app:hmc-diagnostics}

Let $N_s=N^3$ denote the number of lattice sites and $L=N\Delta x$ the box length. For configuration $i$, define $\bar\phi_i=N_s^{-1}\sum_{\bm n}\phi_{i,\bm n}$ and $\delta\phi_{i,\bm n}=\phi_{i,\bm n}-\bar\phi_i$. We measure the spatial correlation along the three lattice axes,
\begin{equation}
 C_i^{\rm sub}(r)=\frac{1}{3N_s}\sum_{\alpha=1}^{3}\sum_{\bm n}
 \delta\phi_{i,\bm n}\delta\phi_{i,\bm n+\ell\hat e_\alpha},
 \qquad r=\ell\Delta x.
 \label{eq:hmc-subtracted-correlation}
\end{equation}
We denote the correlations at separations of four and eight lattice spacings by $C_4$ and $C_8$, corresponding to $r=3$ and $6$ in simulation units.

With the discrete Fourier transform
$\widetilde{\delta\phi}_i(\bm k)=\sum_{\bm n}\delta\phi_{i,\bm n}\ee^{-\mathrm i\bm k\cdot\bm n\Delta x}$,
the field power spectrum and lattice momentum are
\begin{equation}
 P_i(\bm k)=\frac{(\Delta x)^3}{N_s}|\widetilde{\delta\phi}_i(\bm k)|^2,
 \qquad \widehat k^2=\frac4{(\Delta x)^2}
 \sum_{\alpha=1}^3\sin^2\left(\frac{k_\alpha\Delta x}{2}\right).
 \label{eq:hmc-spectrum-definition}
\end{equation}
We use the same normalization for the Langevin spectra in Section~\ref{sec:survivor-static-check}. To monitor long-wavelength fluctuations in the HMC chains, we average over the six lowest nonzero momentum modes and the next twelve,
\begin{equation}
 P_{1,i}=\frac16\sum_{\bm m^2=1}P_i(2\pi\bm m/L),
 \qquad P_{2,i}=\frac1{12}\sum_{\bm m^2=2}P_i(2\pi\bm m/L).
 \label{eq:hmc-low-momentum-power}
\end{equation}
We monitor the mean field, field variance, configurational energy density, $C_4$, $C_8$, $P_1$, $P_2$ and $S$ on each of the four soft HMC chains. We measure these observables every five proposals and save configurations every 100 proposals. To assess agreement between chains, we use the larger of the rank-normalized and folded split $\widehat R$ estimates~\cite{Gelman:1992,Vehtari:2021rhat}. Table~\ref{tab:hmc-source-rhat} compares the full sampling periods and, at the highest temperature, the later part of the histories.

\begin{table}[t]
\centering
\begin{tabular}{lrrrr}
\toprule
Observable & $T=0.740$ & $T=0.750$ & $T=0.760$ & $T=0.760$, last half \\
\midrule
$\bar\phi$ & 1.001 & 1.011 & 1.044 & 1.109 \\
$\sigma_\phi^2$ & 1.001 & 1.013 & 1.019 & 1.097 \\
$\mathcal U_{\lat}/\vol$ & 1.000 & 1.009 & 1.014 & 1.045 \\
$C_4$ & 1.002 & 1.013 & 1.026 & 1.113 \\
$C_8$ & 1.002 & 1.011 & 1.024 & 1.120 \\
$P_1$ & 1.002 & 1.004 & 1.023 & 1.061 \\
$P_2$ & 1.001 & 1.010 & 1.060 & 1.214 \\
$S$ & 1.002 & 1.022 & 1.021 & 1.127 \\
\bottomrule
\end{tabular}
\caption{Split $\widehat R$ for the soft HMC chains over the proposal ranges in Table~\ref{tab:hmc-initial-ensembles}. The last column uses only proposals in $(72000,144000]$ at $T=0.760$.}
\label{tab:hmc-source-rhat}
\end{table}

\begin{figure}[htbp]
\centering
\includegraphics[width=.47\textwidth]{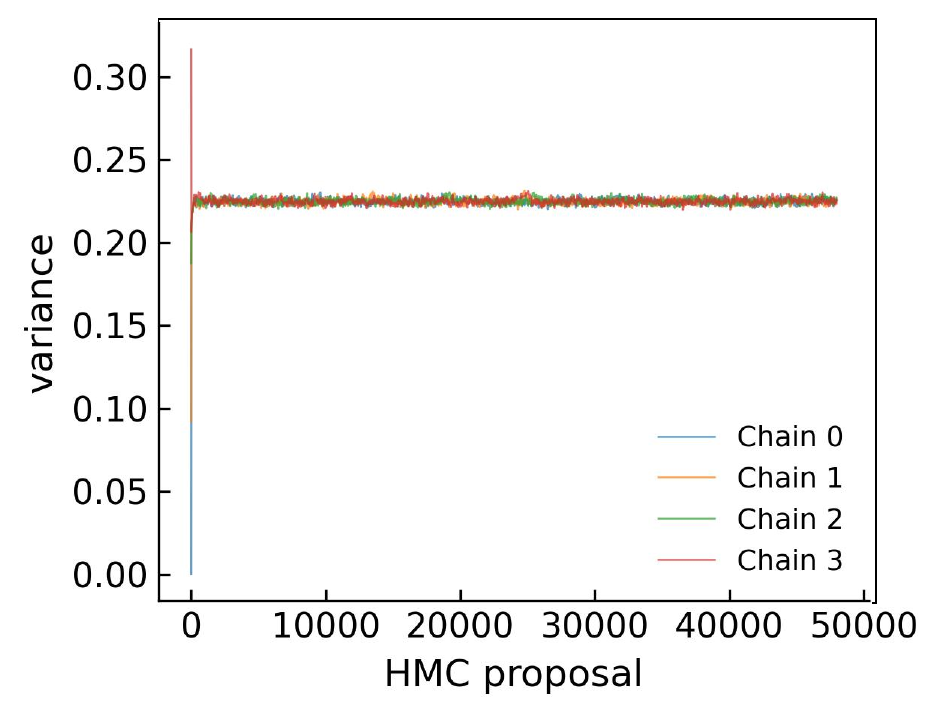}\hfill
\includegraphics[width=.47\textwidth]{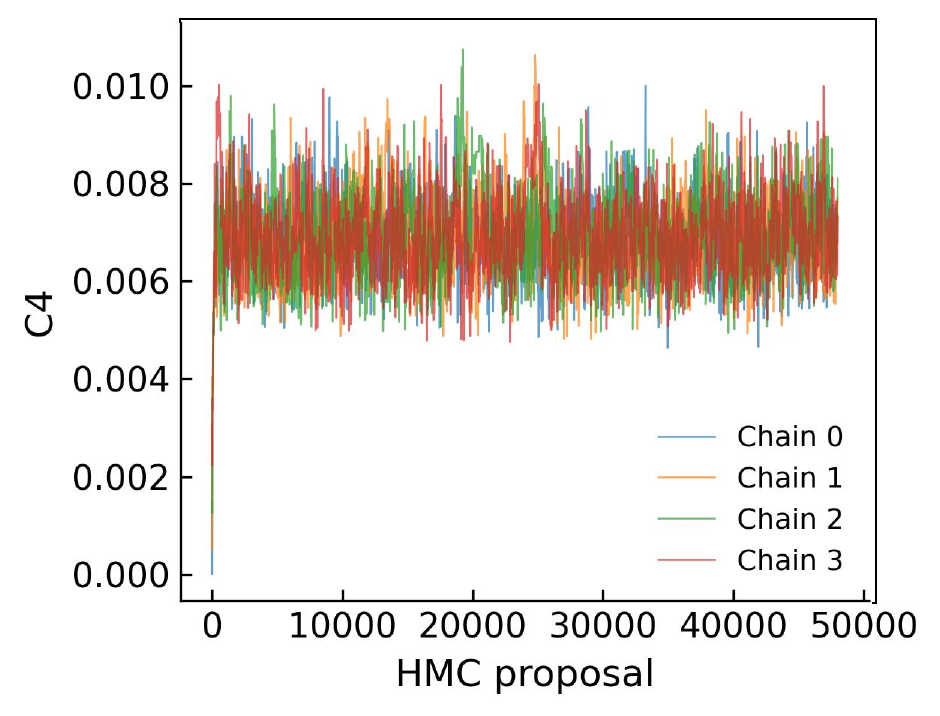}\\[1ex]
\includegraphics[width=.47\textwidth]{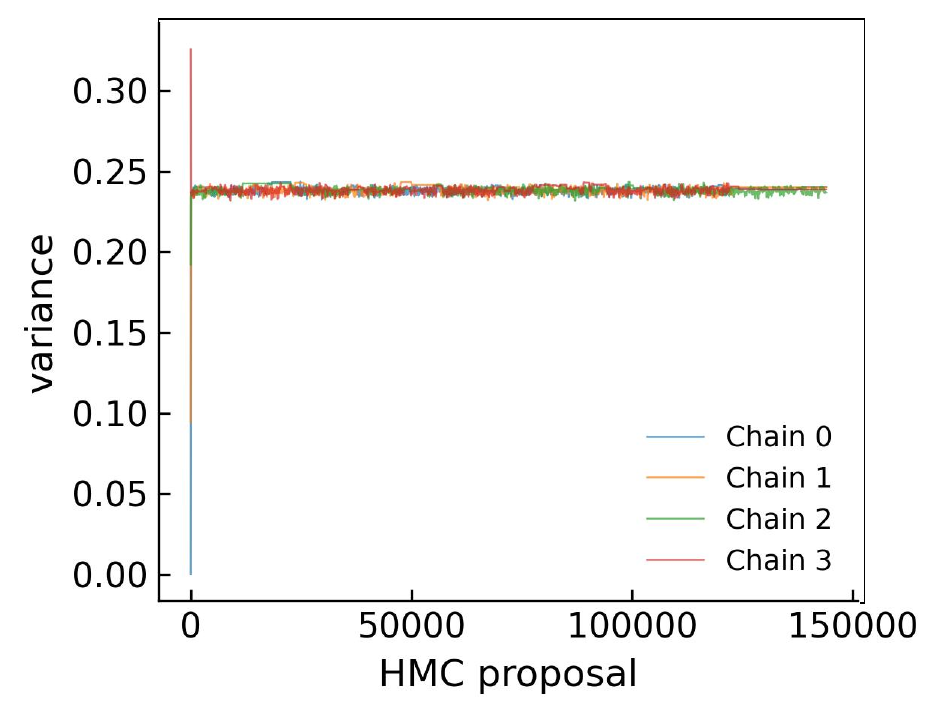}\hfill
\includegraphics[width=.47\textwidth]{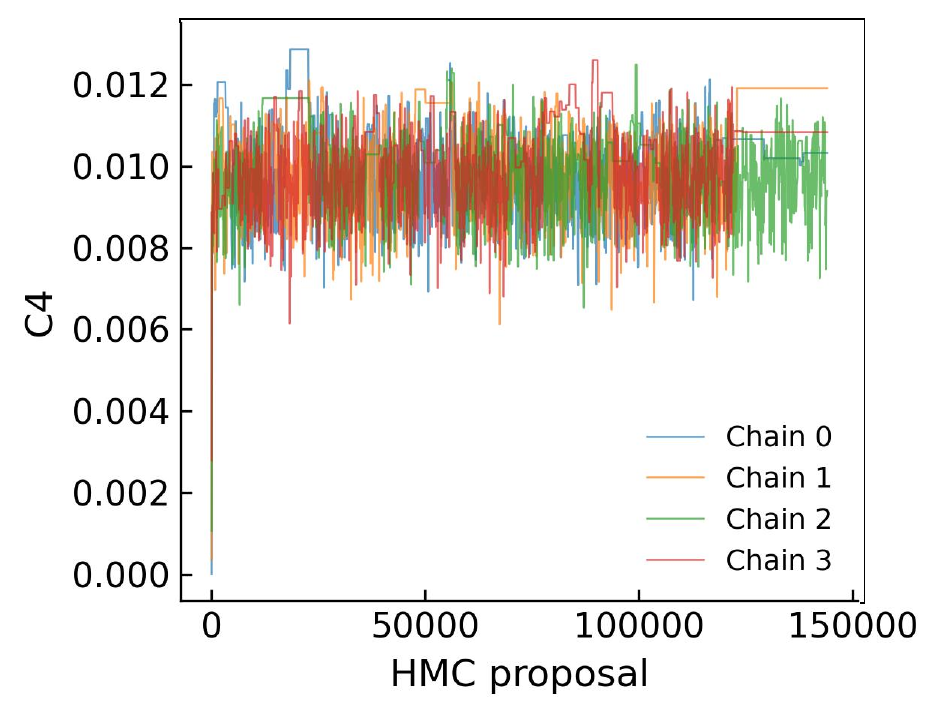}
\caption{Field variance (left) and $C_4$ (right) along the four soft HMC chains at $T=0.740$ (top) and $T=0.760$ (bottom), plotted against proposal number.}
\label{fig:hmc-soft-traces}
\end{figure}

Figure~\ref{fig:hmc-soft-traces} compares the field variance and the fixed-distance correlation $C_4$, which probes spatial structure during metastable sampling~\cite{Hirvonen:2026prl}. The four chains show similar fluctuations at $T=0.740$. At $T=0.760$, several chains spend extended periods in the same configuration late in the run. The increase in $\widehat R$ for the later period is largest for the long-wavelength observable $P_2$.

For the retained configurations, the measured initial momentum variances agree with Eq.~\eqref{eq:thermal-momenta} at all three temperatures.

To test how the sampling period affects the Hamiltonian crossing rate at $T=0.760$, we group the retained fields by the proposal number in their source chain. Proposals in $(1000,72000]$ and $(72000,144000]$ contribute 292 and 252 initial fields, respectively. Fitting both groups over $(8.8,13.0]$ gives rates per unit volume of $3.89\times10^{-6}$ and $3.79\times10^{-6}$, close to the full-sample estimate of $3.84\times10^{-6}$.

\FloatBarrier
\IfFileExists{JHEP.bst}{\bibliographystyle{JHEP}}{\bibliographystyle{unsrtnat}}
\bibliography{references}
\end{document}